\documentclass[10pt,twocolumn]{article}

\usepackage[letterpaper,top=0.8in,bottom=0.85in,left=0.68in,right=0.68in,columnsep=0.25in]{geometry}
\usepackage[utf8]{inputenc}
\usepackage[T1]{fontenc}
\usepackage{mathptmx}
\usepackage{microtype}
\usepackage{xcolor}
\usepackage{graphicx}
\usepackage{booktabs}
\usepackage{multirow}
\usepackage{array}
\usepackage{amsmath,amssymb,amsthm}
\usepackage{mathtools}
\usepackage{algorithm}
\usepackage{algpseudocode}
\usepackage{subcaption}
\usepackage{enumitem}
\usepackage[numbers,sort&compress]{natbib}
\usepackage{tikz}
\usepackage{pgfplots}
\pgfplotsset{compat=1.18}
\usetikzlibrary{arrows.meta,positioning,shapes.geometric,fit,calc,backgrounds,patterns}

\definecolor{navy}{HTML}{1B365D}
\definecolor{tealc}{HTML}{0E7C7B}
\definecolor{amberc}{HTML}{D97706}
\definecolor{crimsonc}{HTML}{B91C1C}
\definecolor{slatec}{HTML}{475569}
\definecolor{lightblue}{HTML}{EBF3FA}
\definecolor{lightteal}{HTML}{E6F5F5}
\definecolor{lightamber}{HTML}{FEF3C7}
\definecolor{lightred}{HTML}{FEE2E2}

\usepackage[colorlinks=true,linkcolor=navy,citecolor=tealc,urlcolor=navy]{hyperref}

\newtheorem{proposition}{Proposition}

\setlist[itemize]{leftmargin=1.3em,topsep=2pt,itemsep=1pt}
\setlist[enumerate]{leftmargin=1.5em,topsep=2pt,itemsep=1pt}
\newcommand{\R}{\mathbb{R}}

\newcommand{\qtil}{\tilde{\mathbf{q}}}

\newcommand{\muvec}{\boldsymbol{\mu}}
\newcommand{\vbar}{\bar{\mathbf{v}}}
\newcommand{\method}{\textsc{Birch-TC}}
\newcommand{\methodoff}{\textsc{Birch-TC-LRU}}

\title{\vspace{-1.2em}\textbf{Virtualizing Long-Context KV Caches with Multipole Far-Field Approximations: Zero-Sync GPU-LRU Offloading Beyond VRAM Limits}}

\author{
  B\'erenger Bramas\thanks{Preprint. Code and full experimental logs are available in the accompanying repository:
                            \url{https://gitlab.inria.fr/bramas/treecode-attention}} \\
  \small Inria, CAMUS Team, France \\
  \small ICube, ICPS Team, France \\
  \small University of Strasbourg, France \\
  \small berenger.bramas@inria.fr
\and
  Cl\'ement Flint \\
  \small Inria, CAMUS Team, France \\
  \small ICube, ICPS Team, France \\
  \small University of Strasbourg, France
}
\date{}

\begin{document}

\maketitle

\begin{abstract}
Long-context Large Language Model (LLM) serving faces a hard GPU memory capacity wall: even with Grouped-Query Attention (GQA), serving Llama-3.1-8B at 128k tokens consumes $16\text{--}25\,\text{GB}$ of KV state per sequence---exceeding 32\,GB consumer GPUs for a single request and saturating 96\,GB H100 accelerators at batch size $B=4$. Existing CPU-offloaded KV systems either stream large token fractions across PCIe on every decode step or rely on hard token pruning that degrades perplexity and needle recall when caches are heavily compressed. Building on Treecode Attention (\method{}), we introduce \textbf{\methodoff{}}, a training-free, zero-synchronization KV-cache virtualization engine that exploits multipole far-field approximations to decouple attention accuracy from raw KV-cache VRAM residency. \methodoff{} keeps compact BIRCH multipole summaries (\emph{\'Etage~B}: centroids, radii, and rank-4 Stein quadrupole moments) permanently in GPU VRAM while offloading all raw CSR-packed $(K, V)$ leaf vectors (\emph{\'Etage~C}) to CPU mapped pinned RAM accessed via zero-copy Unified Virtual Addressing (UVA). Because 95--99\% of distant leaves are evaluated directly on GPU in $p=2$ or $p=0$ far-field tiers without touching host RAM, only the 1.3--5.0\% critical particle-to-particle (P2P) leaves query a fixed GPU-resident LRU cache pool. We co-design (i) a provably race-free, two-pass GPU-side LRU resolver and parallel UVA promoter in Triton that are 100\% CUDA-Graph safe and require zero host synchronization, (ii) a zero-OOM layer-wise exact prefill engine requiring only $1/L$ of full KV VRAM, (iii) an append-only immutable online flusher with zero CPU fetch-back and zero LRU invalidation, and (iv) a multi-request batching layer (\texttt{merge\_batch}) with zero peak-memory overshoot. On isolated CUDA-Graph micro-benchmarks, zero-copy UVA outperforms explicit batched H2D DMA by \textbf{2.09$\times$--2.44$\times$} on an NVIDIA RTX~5090 and \textbf{3.75$\times$--4.72$\times$} on an NVIDIA H100~NVL while reducing KV VRAM by \textbf{3.5$\times$--11.7$\times$}. End-to-end on a 32\,GB RTX~5090, \methodoff{} unlocks full 128k Llama-3.1-8B decoding (41.6\,GB full-GPU OOM) in \textbf{22.7\,GB} VRAM at \textbf{22.0\,ms/tok} (\textbf{45.5\,tok/s}, \textbf{84.6\%} LRU hit, \textbf{29.3\,MB/tok} PCIe, \emph{Moby Dick} $\text{PPL}=12.463$ vs.\ exact $12.491$). On a single 96\,GB H100~NVL, \methodoff{} scales independent multi-request serving to \textbf{1,048,568 cumulative tokens} (\textbf{130.5\,GB} raw KV) inside \textbf{64.7--68.5\,GB} VRAM---achieving \textbf{326.6\,tok/s} aggregate at $B=16\times 64\text{k}$ (\textbf{3.62$\times$} Exact $B=4$ throughput with only $+4.7\,\text{ms/step}$, \textbf{86.7\%} LRU hit, \textbf{19.8\,MB/tok} PCIe) and \textbf{158.0\,tok/s} with \textbf{24/24} multi-needle recall at $B=8\times 128\text{k}$.
\end{abstract}

\section{Introduction}
\label{sec:intro}

Autoregressive decoding of long-context Large Language Models (LLMs) hits two coupled hardware walls: \emph{memory bandwidth} and \emph{memory capacity}. While recent kernel-level and sparse-attention advances~\citep{dao2023flashdecoding,tang2024quest,bramas2026treecodeattention} substantially reduce HBM/GDDR traffic during token generation, GPU VRAM capacity remains the hard ceiling governing both the maximum sequence length accessible on workstation GPUs and the maximum serving concurrency achievable on datacenter accelerators. Even with Grouped-Query Attention (GQA)~\citep{ainslie2023gqa}, a BF16 Llama-3.1-8B model~\citep{dubey2024llama3} ($L=32$ layers, $H_{\mathrm{kv}}=8$ KV heads, $d=128$) requires $16.0\,\text{GiB}$ of weights plus $128\,\text{KiB}$ per token of raw KV state:
\begin{itemize}
    \item \textbf{Single-request consumer wall:} A single 128k-token request requires $16\,\text{GB}$ of raw KV cache alone and $37.4\text{--}41.6\,\text{GB}$ total VRAM during prefill and decoding---causing immediate Out-Of-Memory (OOM) failure on 24--32\,GB GPUs such as the NVIDIA RTX~4090 or RTX~5090.
    \item \textbf{Batched datacenter wall:} Serving $B=16$ concurrent 64k-token users or $B=8$ concurrent 128k-token users ($\approx 1.05\text{M}$ cumulative tokens) requires \textbf{130.5\,GB} of raw KV cache alone, exceeding even a 96\,GB NVIDIA H100~NVL without multi-GPU tensor/pipeline parallelism.
\end{itemize}

Standard systems address the capacity wall by offloading cold KV-cache blocks to abundant, inexpensive host DRAM~\citep{sheng2023flexgen,lee2024infinigen,sun2024shadowkv,liu2024retrievalattention,chen2024arkvale}. However, PCIe interconnects (32--64\,GB/s unidirectional on PCIe Gen4/Gen5) are $28\times\text{--}60\times$ slower than GPU HBM/GDDR (1.8--3.9\,TB/s). This bandwidth asymmetry creates a fundamental tension for CPU-offloaded attention:
\begin{enumerate}
    \item \textbf{Exact or high-budget retrieval offload} must transfer 10--25\% of raw KV tokens across PCIe (or execute attention on CPU cores), bottlenecking decode latency at $100\text{--}400\,\text{ms/step}$ or stalling behind synchronous host--device coordination.
    \item \textbf{Aggressive hard-eviction offload} (transferring $<2\%$ of tokens and discarding the rest) destroys distributional fidelity on diffuse contexts such as literary prose or multi-document synthesis, causing severe perplexity spikes and KL divergence inflation~\citep{bramas2026treecodeattention}.
\end{enumerate}

\paragraph{Key Insight: Multipole Far-Field Virtualization.}
In our companion paper, \method{}~\citep{bramas2026treecodeattention} demonstrated that long-context KV attention can be evaluated via a continuous, four-tier multipole hierarchy over BIRCH metric balls~\citep{zhang1996birch}: exact sinks/recent tokens (Tier~0), exact particle-to-particle (P2P) evaluation on critical leaves (Tier~1), rank-$r$ spectral quadrupole ($p=2$) far-field corrections derived from Stein's identity (Tier~2), and centroid monopole ($p=0$) approximations (Tier~3). Crucially, \method{} matches exact perplexity and multi-needle recall while opening as few as \textbf{0.5\%--3.4\%} of middle tokens in exact P2P---because 96\%--99.5\% of distant tokens are accurately represented by compact GPU-side multipole moments.

This physical separation makes \method{} uniquely suited for \emph{KV-cache virtualization}. Unlike sparse top-$k$ systems that must either transfer or discard cold tokens, \methodoff{} keeps the compact multipole summaries (\emph{\'Etage~B}) permanently in GPU VRAM while offloading all raw CSR-packed $(K, V)$ leaf vectors (\emph{\'Etage~C}) to host pinned RAM. Consequently:
\begin{itemize}
    \item \textbf{Zero PCIe traffic for the far field:} 95\%--99\% of leaves never touch host RAM; their $p=2$ and $p=0$ contributions are computed entirely on GPU Tensor Cores.
    \item \textbf{Small hot working set with high temporal locality:} Autoregressive decoding queries drift smoothly across consecutive tokens. The tiny fraction (1.3\%--5.0\%) of leaves opened in P2P exhibits \textbf{84.6\%--89.4\%} hit rates in a modest GPU-resident LRU cache ($10\%\text{--}20\%$ of raw KV capacity), collapsing PCIe traffic to just \textbf{17.3--29.3\,MB per generated token}---less than $0.5\,\text{ms}$ on PCIe Gen5!
    \item \textbf{Zero-copy UVA inside CUDA Graphs:} By mapping pinned host RAM directly into the GPU address space (\texttt{cudaHostGetDevicePointer}) and running a race-free two-pass LRU controller entirely on GPU in Triton, \methodoff{} eliminates host--device synchronization, avoids CPU-side scatter/gather staging overheads, and stays 100\% CUDA-Graph compatible.
\end{itemize}

\paragraph{Contributions.}
This paper presents the design, formal correctness invariants, and empirical evaluation of \methodoff{}:
\begin{enumerate}
    \item \textbf{Three-Tier Multipole Memory Virtualization (\S\ref{sec:architecture}):} A hardware-aware separation of GPU-resident \'Etage~B multipole summaries, a fixed-capacity GPU-LRU leaf pool, and CPU mapped pinned \'Etage~C raw KV storage, analyzed via a joint VRAM/PCIe roofline model and compared empirically against explicit batched H2D DMA.
    \item \textbf{Race-Free Two-Pass GPU-LRU Engine in Triton (\S\ref{sec:lru}):} Two zero-synchronization, CUDA-Graph-safe GPU-LRU architectures---parallel per-head SRAM Exact-LRU and shared layer-wide vectorized Block-Clock LRU---proven race-free across all Split-$K$ CTAs (Proposition~\ref{prop:racefree}), with graceful direct-UVA overflow fallback and compile-time zero-overhead statistics (\texttt{TRACK\_STATS}).
    \item \textbf{Zero-OOM Lifecycle: Layer-Wise Prefill, Immutable Flush \& Multi-Request Batching (\S\ref{sec:lifecycle}):} A layer-wise exact prefill engine requiring only $1/L$ of full KV VRAM, an append-only immutable online flusher that never fetches leaves back from CPU or invalidates live LRU slots, and a zero-overshoot \texttt{merge\_batch} engine supporting $B$ independent long-context requests with $\text{peak} = \text{current}$ VRAM.
    \item \textbf{Breaking Single-GPU Consumer and Datacenter VRAM Walls (\S\ref{sec:experiments}):} Verified across NVIDIA RTX~5090 (32\,GB Blackwell) and H100~NVL (96\,GB Hopper):
    \begin{itemize}
        \item \emph{Zero-copy UVA vs.\ DMA:} \textbf{2.09$\times$--2.44$\times$} faster on RTX~5090 and \textbf{3.75$\times$--4.72$\times$} faster on H100~NVL, with \textbf{3.5$\times$--11.7$\times$} KV VRAM reduction and $\le 6.1\times 10^{-5}$ FP16 numerical parity.
        \item \emph{32\,GB Consumer 128k Unlock:} Llama-3.1-8B 128k runs in \textbf{22.7\,GB} peak VRAM (vs.\ 41.6\,GB full-GPU OOM) at \textbf{22.0\,ms/tok} (\textbf{45.5\,tok/s}, \textbf{84.6\%} hit, \emph{Moby Dick} $\text{PPL}=12.463$ vs.\ exact $12.491$), and retrieves 3/3 RULER needles in 26.3\,GB.
        \item \emph{1M-Token Batched Serving on 1$\times$ H100:} Scales Llama-3.1-8B to \textbf{1,048,568 cumulative tokens} (\textbf{130.5\,GB} raw KV) inside \textbf{64.7--68.5\,GB} VRAM, delivering \textbf{326.6\,tok/s} at $B=16\times 64\text{k}$ (\textbf{3.62$\times$} Exact $B=4$ throughput, $20.4\,\text{tok/s/user}$, \textbf{86.7\%} hit, \textbf{19.8\,MB/tok} PCIe) and \textbf{158.0\,tok/s} with \textbf{24/24} needles at $B=8\times 128\text{k}$.
    \end{itemize}
\end{enumerate}

\section{Background and Virtualized Memory Architecture}
\label{sec:architecture}

\subsection{Recap: Four-Tier Multipole Treecode Attention}
\label{sec:recap}
For a KV head $h \in \{0,\dots,H_{\mathrm{kv}}-1\}$ shared by a GQA group of $G$ query heads $\{\qtil_g\}_{g=1}^G \subset \R^d$ ($\qtil_g = \mathbf{q}_g / \sqrt{d}$), \method{}~\citep{bramas2026treecodeattention} partitions the $N$ cached KV pairs into a small exact \emph{Tier~0} set (64 attention sinks, 1024 recent tokens, and micro-leaf outliers with $n<4$ capped at 4\%) and $M$ middle BIRCH balls $\mathcal{C}_1,\dots,\mathcal{C}_M$ of bounded cardinality $n_m \le B_{\max} = 64$. Each leaf $\mathcal{C}_m$ stores:
\begin{itemize}
    \item \textbf{Multipole summaries (\'Etage~B):} key centroid $\muvec_m \in \R^d$, value mean $\vbar_m \in \R^d$, cardinality $n_m$, ball radius $R_m$, rank-$r$ ($r=4$) routing subspace $\mathbf{U}_m \in \R^{d\times r}$ with residual variance $v_{\mathrm{res},m}$, and spectral quadrupole value-tilt factors $\mathbf{W}_{p2,m} \in \R^{r\times d}$ obtained via GPU Cholesky-QR subspace iteration.
    \item \textbf{Raw leaf vectors (\'Etage~C):} CSR-packed contiguous arrays $\mathbf{K}_{\mathrm{packed}}, \mathbf{V}_{\mathrm{packed}} \in \R^{N_{\mathrm{mid}}\times d}$ indexed by $(\texttt{leaf\_start}[h,m], \texttt{leaf\_count}[h,m])$ with 0\% padding waste.
\end{itemize}
At each decode step, an Extreme-Value Multipole Acceptance Criterion (EVT-MAC) scores every leaf using an upper confidence bound $s_{\mathrm{ucb}}(h,m) = \max_{g} \big(\qtil_{h,g}^\top \muvec_{h,m} + \min(\beta \hat{\sigma}_{h,g,m}, 9.0)\big)$ against an adaptive partition-function threshold $\tau_{\mathrm{p2p}} \cdot Z_{\mathrm{tree}}$, routing each leaf into Tier~1 (exact P2P), Tier~2 (quadrupole $p=2$ using Stein's identity~\citep{stein1981estimation}), or Tier~3 (monopole $p=0$).

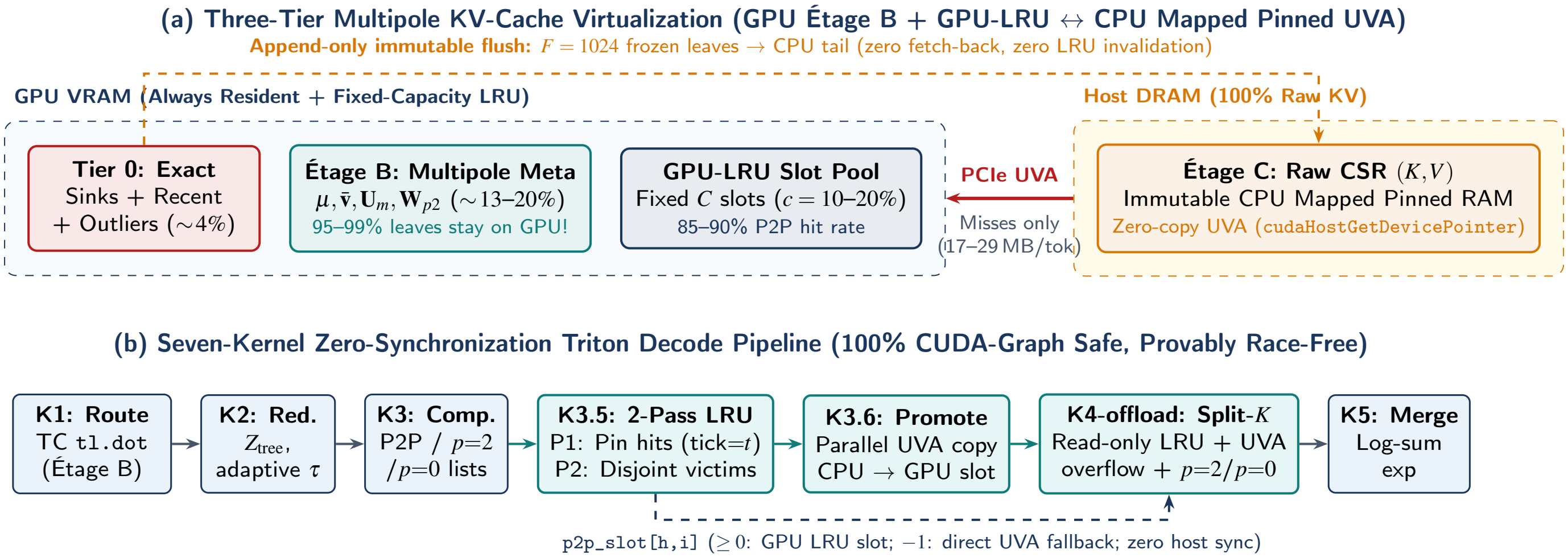
\begin{figure*}[t]
\centering
\resizebox{\textwidth}{!}{%
\begin{tikzpicture}[
    font=\sffamily\footnotesize,
    box/.style={draw=#1, fill=#1!10, rounded corners=3pt, thick, align=center, inner sep=5pt, minimum height=34pt},
    kbox/.style={draw=navy, fill=lightblue, rounded corners=2.5pt, semithick, align=center, inner sep=4pt, minimum height=34pt, minimum width=1.95cm},
    newkbox/.style={draw=tealc, fill=lightteal, rounded corners=2.5pt, thick, align=center, inner sep=4pt, minimum height=34pt, minimum width=2.15cm},
    arr/.style={-{Stealth[length=5pt]}, thick, color=slatec},
]

\node[box=crimsonc, minimum width=2.85cm] (tier0) {\textbf{Tier 0: Exact}\\Sinks + Recent\\+ Outliers ($\sim\!4\%$)};
\node[box=tealc, minimum width=3.55cm, right=0.35cm of tier0] (etageb) {\textbf{\'Etage B: Multipole Meta}\\$\muvec, \vbar, \mathbf{U}_m, \mathbf{W}_{p2}$ ($\sim\!13\text{--}20\%$)\\\textcolor{tealc}{\scriptsize 95--99\% leaves stay on GPU!}};
\node[box=navy, minimum width=3.35cm, right=0.35cm of etageb] (gpulru) {\textbf{GPU-LRU Slot Pool}\\Fixed $C$ slots ($c=10\text{--}20\%$)\\\textcolor{navy}{\scriptsize 85--90\% P2P hit rate}};

\begin{scope}[on background layer]
  \node[draw=navy, dashed, rounded corners=4pt, fill=lightblue!35, inner sep=8pt, fit=(tier0)(etageb)(gpulru),
        label={[font=\sffamily\bfseries\scriptsize, color=navy, anchor=south west, yshift=1pt]north west:GPU VRAM (Always Resident + Fixed-Capacity LRU)}] (gpubox) {};
\end{scope}

\node[box=amberc, minimum width=3.95cm, right=2.15cm of gpulru] (etagec) {\textbf{\'Etage C: Raw CSR $(K,V)$}\\Immutable CPU Mapped Pinned RAM\\\textcolor{amberc}{\scriptsize Zero-copy UVA (\texttt{cudaHostGetDevicePointer})}};

\begin{scope}[on background layer]
  \node[draw=amberc, dashed, rounded corners=4pt, fill=lightamber!35, inner sep=8pt, fit=(etagec),
        label={[font=\sffamily\bfseries\scriptsize, color=amberc, anchor=south west, yshift=1pt]north west:Host DRAM (100\% Raw KV)}] (cpubox) {};
\end{scope}

\draw[{Stealth[length=5pt]}-, very thick, color=crimsonc] (gpubox.east) -- (cpubox.west)
  node[midway, above=2pt, font=\sffamily\bfseries\scriptsize, color=crimsonc] {PCIe UVA}
  node[midway, below=2pt, font=\sffamily\scriptsize, color=slatec, align=center] {Misses only\\(17--29\,MB/tok)};

\draw[arr, dashed, color=amberc] (tier0.north) -- ++(0,0.88) -| (etagec.north)
  node[pos=0.25, above=2pt, font=\sffamily\scriptsize, color=amberc] {\textbf{Append-only immutable flush:} $F=1024$ frozen leaves $\to$ CPU tail (zero fetch-back, zero LRU invalidation)};

\path let \p1 = (gpubox.west), \p2 = (cpubox.east), \p3 = (gpubox.north) in
  node[font=\sffamily\bfseries\small, color=navy] (titleA) at ({0.5*(\x1+\x2)}, {\y3 + 1.25cm})
  {(a) Three-Tier Multipole KV-Cache Virtualization (GPU \'Etage B + GPU-LRU $\leftrightarrow$ CPU Mapped Pinned UVA)};

\node[kbox, below=1.45cm of gpubox.south west, anchor=north west, xshift=0.10cm] (k1) {\textbf{K1: Route}\\TC \texttt{tl.dot}\\(\'Etage B)};
\node[kbox, minimum width=1.65cm, right=0.35cm of k1] (k2) {\textbf{K2: Red.}\\$Z_{\mathrm{tree}}$,\\adaptive $\tau$};
\node[kbox, minimum width=1.75cm, right=0.35cm of k2] (k3) {\textbf{K3: Comp.}\\P2P / $p{=}2$\\/$p{=}0$ lists};
\node[newkbox, minimum width=2.60cm, right=0.35cm of k3] (k35) {\textbf{K3.5: 2-Pass LRU}\\P1: Pin hits ($\text{tick}{=}t$)\\P2: Disjoint victims};
\node[newkbox, minimum width=2.30cm, right=0.35cm of k35] (k36) {\textbf{K3.6: Promote}\\Parallel UVA copy\\CPU $\to$ GPU slot};
\node[newkbox, minimum width=2.70cm, right=0.35cm of k36] (k4) {\textbf{K4-offload: Split-$K$}\\Read-only LRU + UVA\\overflow + $p{=}2$/$p{=}0$};
\node[kbox, minimum width=1.65cm, right=0.35cm of k4] (k5) {\textbf{K5: Merge}\\Log-sum\\exp};

\path let \p1 = (k1.west), \p2 = (k5.east), \p3 = (gpubox.south) in
  node[font=\sffamily\bfseries\small, color=navy] (titleB) at ({0.5*(\x1+\x2)}, {\y3 - 0.85cm})
  {(b) Seven-Kernel Zero-Synchronization Triton Decode Pipeline (100\% CUDA-Graph Safe, Provably Race-Free)};

\draw[arr] (k1) -- (k2);
\draw[arr] (k2) -- (k3);
\draw[arr, color=tealc] (k3) -- (k35);
\draw[arr, color=tealc] (k35) -- (k36);
\draw[arr, color=tealc] (k36) -- (k4);
\draw[arr] (k4) -- (k5);

\draw[arr, dashed, color=navy] (k35.south) -- ++(0,-0.32) -| (k4.south)
  node[pos=0.25, below=1pt, font=\sffamily\scriptsize, color=navy] {\texttt{p2p\_slot[h,i]} ($\ge 0$: GPU LRU slot; $-1$: direct UVA fallback; zero host sync)};

\end{tikzpicture}%
}
\caption{\textbf{Overview of \methodoff{}.} (a)~Multipole summaries (\'Etage~B) and Tier~0 stay GPU-resident so 95--99\% of distant leaves are evaluated in $p=2$/$p=0$ without touching host memory; only the 1.3--5.0\% P2P leaves query a fixed GPU-LRU cache backed by zero-copy CPU mapped pinned UVA RAM (\'Etage~C). (b)~Two new GPU-only Triton kernels (\texttt{K3.5} and \texttt{K3.6}, highlighted in teal) resolve hits/victims in two race-free passes and promote misses via coalesced UVA loads before read-only Split-$K$ evaluation (\texttt{K4-offload}).}
\label{fig:arch}
\end{figure*}

\subsection{Three-Tier Physical Memory Virtualization}
\label{sec:three_tier}
A critical architectural property of \method{} is that \'Etage~B and \'Etage~C have radically different sizes and access frequencies. As illustrated in Figure~\ref{fig:arch}(a), \methodoff{} maps the KV hierarchy onto three physical storage tiers:
\begin{enumerate}
    \item \textbf{Tier~A --- Always-Resident GPU Metadata (VRAM):} Tier~0 exact vectors plus \'Etage~B multipole summaries for all $M$ leaves. Every decode step reads \'Etage~B sequentially in \texttt{K1} (routing) and \texttt{K4} ($p=2$/$p=0$ far-field). Crucially, because all far-field evaluations depend solely on \'Etage~B, \emph{95\%--99\% of leaves never require host memory access}.
    \item \textbf{Tier~B --- Fixed-Capacity GPU-LRU Cache Pool (VRAM):} A pre-allocated, fixed-size buffer $(\mathbf{K}_{\mathrm{cache}}, \mathbf{V}_{\mathrm{cache}})$ holding $C$ leaf slots of $B_{\max}=64$ tokens each (total $C_{\mathrm{layer}}$ slots per layer), sized strictly as a physical fraction $c \in [0, 1]$ of offloaded raw KV bytes:
    \begin{equation}
        C_{\mathrm{head}} = \left\lceil \frac{c \cdot N_{\mathrm{mid,head}}}{B_{\max}} \right\rceil, \qquad C_{\mathrm{layer}} = H_{\mathrm{total}} \cdot C_{\mathrm{head}}.
        \label{eq:cache_sizing}
    \end{equation}
    Sizing $C$ relative to $N_{\mathrm{mid}} / B_{\max}$ rather than leaf count $M$ prevents over-allocation when mean leaf occupancy $\bar{n} < 64$ (for Llama-3.1-8B at 128k, this single choice saves $3.85\,\text{GB}$ of VRAM).
    \item \textbf{Tier~C --- Offloaded CPU Mapped Pinned RAM (\'Etage~C):} The immutable CSR-packed $(\mathbf{K}_{\mathrm{packed}}, \mathbf{V}_{\mathrm{packed}})$ buffers reside entirely in page-locked host DRAM (\texttt{pin\_memory=True}) mapped into the GPU's Unified Virtual Address (UVA) space.
\end{enumerate}

\subsection{Analytical VRAM and PCIe Roofline Model}
\label{sec:roofline}
For a model with $L$ layers, $H_{\mathrm{kv}}$ KV heads, batch size $B$ ($H_{\mathrm{total}} = B \cdot H_{\mathrm{kv}}$), head dimension $d=128$, rank $r=4$, and FP16/BF16 precision ($2\,\text{B/elem}$), raw KV state occupies:
\begin{equation}
    V_{\mathrm{raw}} = 4 \, L \, H_{\mathrm{total}} \, N \, d \quad \text{bytes}
\end{equation}
(i.e., $128\,\text{KiB/tok}$ for Llama-3.1-8B).
With mean BIRCH leaf size $\bar{n}$ tokens (typically $\bar{n} \in [25, 45]$ depending on $r_{\mathrm{scale}}$ and sequence diversity), each leaf's \'Etage~B metadata occupies $2(2 + 2r)d + 16 = 2576\,\text{B}$ (storing $\muvec, \vbar, \mathbf{U}_m, \mathbf{W}_{p2,m}$ in FP16 plus scalar metadata). The GPU VRAM footprint of \methodoff{} is therefore:
\begin{equation}
    V_{\mathrm{GPU}} = V_{\mathrm{Tier0}} + \underbrace{\frac{2576}{4d\,\bar{n}} V_{\mathrm{raw}}}_{V_{\text{\'EtageB}} \approx \frac{5.03}{\bar{n}} V_{\mathrm{raw}}} + \underbrace{c \, V_{\mathrm{raw}}}_{V_{\mathrm{LRU}}}.
    \label{eq:vram_model}
\end{equation}
For $\bar{n} \approx 40$ (our compact configuration, $r_{\mathrm{scale}}=1.60$), $V_{\text{\'EtageB}} \approx 0.125\,V_{\mathrm{raw}}$ (only $12.5\%$ of raw KV!). Adding a $c=15\%$ GPU-LRU pool and $\sim 4\%$ Tier~0 yields total GPU KV storage of only $\approx 31\%$ of $V_{\mathrm{raw}}$---a \textbf{$3.2\times$ compression in VRAM} (and up to \textbf{$11.7\times$} at $c=0\%$) while keeping 100\% of raw KV recallable from host RAM.

Now consider the PCIe traffic per decode step. Let $f_{\mathrm{p2p}}$ be the fraction of tokens opened in exact P2P ($f_{\mathrm{p2p}} \in [0.013, 0.050]$ in \method{}) and $h_{\mathrm{LRU}} \in [0, 1]$ be the GPU-LRU hit rate. Only P2P misses traverse PCIe:
\begin{equation}
    \text{PCIe}_{\mathrm{step}} = f_{\mathrm{p2p}} \, (1 - h_{\mathrm{LRU}}) \, V_{\mathrm{raw}}.
    \label{eq:pcie_model}
\end{equation}
For $B=16 \times 64\text{k}$ Llama-3.1-8B ($V_{\mathrm{raw}} = 130.5\,\text{GB}$), with $f_{\mathrm{p2p}} = 2.0\%$ and $h_{\mathrm{LRU}} = 86.7\%$, Eq.~\eqref{eq:pcie_model} predicts only $\approx 316\,\text{MB/step}$ ($19.8\,\text{MB/tok}$). At $40\,\text{GB/s}$ effective PCIe Gen5 bandwidth, this entire 1M-token host traffic takes under $8\,\text{ms/step}$ across all 32 layers---a fraction of the $\sim 40\,\text{ms}$ dense MLP/projection latency! In contrast, a non-multipole offloaded retriever with $f_{\mathrm{p2p}} = 15\%$ and $h_{\mathrm{LRU}} = 50\%$ would move $9.8\,\text{GB/step}$ ($>240\,\text{ms/step}$), collapsing throughput by $6\times$.

\subsection{Why Zero-Copy UVA Beats Managed Memory and Explicit DMA}
\label{sec:uva_vs_dma}
Three CUDA mechanisms exist for reading offloaded host KV blocks on misses:
\begin{enumerate}
    \item \textbf{CUDA Managed Memory (\texttt{cudaMallocManaged}):} Relies on hardware 4\,KB/2\,MB page faults and OS page-table migrations. During sparse P2P leaf accesses ($n_m \le 64$ tokens $= 16\text{--}32\,\text{KB}$), page-fault traps incur tens of microseconds of stall per fault, induce severe write/eviction thrashing, and are incompatible with deterministic CUDA Graph capture.
    \item \textbf{Explicit Batched H2D DMA (\texttt{cudaMemcpyAsync}):} Requires either synchronizing the GPU miss list back to CPU (breaking CUDA Graphs and stalling the stream every layer) or launching scatter/gather staging copies via a bounce buffer. Even with an optimized GPU-driven staging path, copying irregular variable-length CSR leaves via CPU/DMA staging incurs kernel-launch, host-buffer allocation, and double-copy overheads.
    \item \textbf{Zero-Copy Mapped Pinned RAM (UVA, Ours):} We allocate CPU tensors with \texttt{pin\_memory=True} (backed by \texttt{cudaHostAllocMapped}) and resolve their GPU-accessible device pointer once at allocation time via \texttt{cudaHostGetDevicePointer} in \texttt{libcudart.so} (zero C++ extensions required). Wrapping this pointer in a lightweight \texttt{\_UvaPtr} object exposes \texttt{.data\_ptr()} directly to Triton kernels. Because each leaf's $(K, V)$ vectors are stored contiguously in CSR order along the $d=128$ dimension ($256\,\text{B/token}$), a warp executing \texttt{tl.load} issues fully coalesced 128\,B PCIe read transactions with zero page faults, zero host synchronization, and 100\% CUDA-Graph compatibility.
\end{enumerate}
As we confirm experimentally in \S\ref{sec:exp_micro}, zero-copy UVA is \textbf{2.09$\times$--2.44$\times$} faster than explicit batched DMA on RTX~5090 and \textbf{3.75$\times$--4.72$\times$} faster on H100~NVL.

\section{Race-Free GPU-Side LRU Engine in Triton}
\label{sec:lru}

To keep decoding 100\% CUDA-Graph safe with zero host synchronization, cache tag lookup, victim eviction, miss promotion, and P2P evaluation must all run asynchronously on the GPU. Extending the five-kernel pipeline of \method{} (\texttt{K1}--\texttt{K5}), \methodoff{} inserts two lightweight cache-management kernels---\texttt{K3.5} (LRU Resolve) and \texttt{K3.6} (UVA Promote)---between leaf compaction (\texttt{K3}) and Split-$K$ evaluation (\texttt{K4-offload}), as depicted in Figure~\ref{fig:arch}(b).

\subsection{Avoiding Inter-Block Races: Two-Pass Decoupled Resolution}
\label{sec:racefree}
A naive design that resolves LRU misses \emph{inside} the Split-$K$ attention kernel \texttt{K4} suffers from fatal data hazards: \texttt{K4} launches $H_{\mathrm{total}} \times S$ concurrent CTAs ($S$ Split-$K$ partitions per KV head), meaning two CTAs sharing the same head (or the same layer-wide pool) could simultaneously evict the same slot (Write--Write race) or evict a slot that another CTA is actively reading for a hit in the same decode step (Read--Write race).

\methodoff{} eliminates all inter-block hazards by construction through strict phase separation and a two-pass resolution protocol in \texttt{K3.5} (Algorithm~\ref{alg:lru}):
\begin{itemize}
    \item \textbf{Bijective metadata:} For each head $h$, \texttt{leaf\_to\_slot}$[h, m] \in \{-1, 0, \dots, C-1\}$ maps leaf $m$ to its resident cache slot ($-1$ if absent), \texttt{slot\_to\_leaf}$[h, s]$ stores the reverse mapping, and \texttt{slot\_tick}$[h, s]$ stores the last-access monotonic step counter $t$.
    \item \textbf{Pass 1 (Hit Pinning):} Iterate over all $n_{\mathrm{p2p}}$ selected leaves in \texttt{p2p\_list}$[h]$. For every hit ($s = \texttt{leaf\_to\_slot}[h,m] \ge 0$), immediately stamp $\texttt{slot\_tick}[h,s] \leftarrow t$ and record $\texttt{p2p\_slot}[h,i] \leftarrow s$. For misses ($s = -1$), record $i$ in a local miss buffer.
    \item \textbf{Pass 2 (Disjoint Victim Eviction):} Iterate over the misses collected in Pass~1. Search for a victim slot $v = \arg\min_{s:\,\texttt{slot\_tick}[h,s] < t} \texttt{slot\_tick}[h,s]$. Because every Pass-1 hit already has $\texttt{slot\_tick} = t$, \emph{no active hit can ever be selected as a victim}. If all $C$ slots already carry timestamp $t$ (which occurs strictly when $n_{\mathrm{p2p}} > C$), the miss is classified as an \textbf{overflow}: we set $\texttt{p2p\_slot}[h,i] \leftarrow -1$ without touching any resident slot. Otherwise, we update the bijection atomically within the owning CTA, stamp $\texttt{slot\_tick}[h,v] \leftarrow t$, and emit $(h, m, v)$ into the flat miss queue.
    \item \textbf{Parallel UVA Promotion (\texttt{K3.6}):} Launches a 2D grid of parallel CTAs (one CTA per miss slot, tiled over $d=128$) that copies each promoted leaf's $(K, V)$ rows from CPU mapped pinned UVA pointers into $\mathbf{K}_{\mathrm{cache}}[v], \mathbf{V}_{\mathrm{cache}}[v]$ via coalesced 128\,B vector loads.
    \item \textbf{Read-Only Split-$K$ Evaluation (\texttt{K4-offload}):} Executes across $H_{\mathrm{total}} \times S$ CTAs with strictly \emph{read-only} access to $(\mathbf{K}_{\mathrm{cache}}, \mathbf{V}_{\mathrm{cache}})$. For each P2P leaf $i$, \texttt{K4-offload} reads $s = \texttt{p2p\_slot}[h,i]$: if $s \ge 0$, it loads from GPU VRAM cache slot $s$; if $s = -1$ (overflow or $C=0$ mode), it seamlessly falls back to reading directly from the CPU UVA pointer.
\end{itemize}

\begin{algorithm}[t]
\caption{Two-Pass Race-Free GPU-LRU Resolver (\texttt{K3.5})}
\label{alg:lru}
\small
\begin{algorithmic}[1]
\Require Head $h$, P2P list $L = \texttt{p2p\_list}[h, 0:n_{\mathrm{p2p}}]$, capacity $C$, step $t$
\Ensure Bijection $(\texttt{leaf\_to\_slot}, \texttt{slot\_to\_leaf})$, miss queue $Q$, slot map $\texttt{p2p\_slot}$
\State \textbf{Pass 1 (Pin all hits in current step):}
\State $n_{\mathrm{miss}} \leftarrow 0$
\For{$i = 0$ \textbf{to} $n_{\mathrm{p2p}} - 1$}
    \State $m \leftarrow L[i]$; \quad $s \leftarrow \texttt{leaf\_to\_slot}[h, m]$
    \If{$s \ge 0$} \Comment{Cache hit}
        \State $\texttt{slot\_tick}[h, s] \leftarrow t$; \quad $\texttt{p2p\_slot}[h, i] \leftarrow s$
    \Else \Comment{Defer miss to Pass 2}
        \State $\texttt{miss\_idx}[n_{\mathrm{miss}}] \leftarrow i$; \quad $n_{\mathrm{miss}} \leftarrow n_{\mathrm{miss}} + 1$
    \EndIf
\EndFor
\State \textbf{Pass 2 (Allocate disjoint victims or mark overflow):}
\State $n_{\mathrm{prom}} \leftarrow 0$
\For{$j = 0$ \textbf{to} $n_{\mathrm{miss}} - 1$}
    \State $i \leftarrow \texttt{miss\_idx}[j]$; \quad $m \leftarrow L[i]$
    \State $v \leftarrow \arg\min_{0 \le s < C} \texttt{slot\_tick}[h, s]$ \Comment{Vectorized SRAM/Clock scan}
    \If{$\texttt{slot\_tick}[h, v] = t$} \Comment{All $C$ slots pinned by current step}
        \State $\texttt{p2p\_slot}[h, i] \leftarrow -1$ \Comment{Graceful direct-UVA overflow}
    \Else
        \State $m_{\mathrm{old}} \leftarrow \texttt{slot\_to\_leaf}[h, v]$
        \If{$m_{\mathrm{old}} \ge 0$} $\texttt{leaf\_to\_slot}[h, m_{\mathrm{old}}] \leftarrow -1$ \EndIf
        \State $\texttt{slot\_to\_leaf}[h, v] \leftarrow m$; \quad $\texttt{leaf\_to\_slot}[h, m] \leftarrow v$
        \State $\texttt{slot\_tick}[h, v] \leftarrow t$; \quad $\texttt{p2p\_slot}[h, i] \leftarrow v$
        \State Append $(h, m, v)$ to $Q$; \quad $n_{\mathrm{prom}} \leftarrow n_{\mathrm{prom}} + 1$
    \EndIf
\EndFor
\end{algorithmic}
\end{algorithm}

\begin{proposition}[Race-Freedom, Bijection, and Numerical Exactness]
\label{prop:racefree}
For any sequence length $N$, batch size $B$, cache capacity $C \ge 0$, and arbitrary P2P selection lists $L_h$ (including $n_{\mathrm{p2p}} > C$ and $C = 0$):
\begin{enumerate}
    \item \textbf{Zero Data Races:} Kernel \texttt{K3.5} completes before \texttt{K3.6} writes only distinct promoted slots $v \in Q$, and \texttt{K3.6} completes before \texttt{K4-offload} reads $(\mathbf{K}_{\mathrm{cache}}, \mathbf{V}_{\mathrm{cache}})$ strictly read-only. No two promotions in $Q$ target the same slot $v$, and no slot hit in Pass~1 is overwritten in Pass~2.
    \item \textbf{Bijection Invariant:} After every decode step, for every resident slot $s$ with $m = \texttt{slot\_to\_leaf}[h,s] \ge 0$, we have $\texttt{leaf\_to\_slot}[h,m] = s$, and no two distinct slots hold the same leaf $m$.
    \item \textbf{Exact Equivalence:} The attention output computed by \methodoff{} is mathematically identical (up to floating-point rounding $\le 6.1\times 10^{-5}$ in FP16) to 100\% GPU-resident \method{}, regardless of hit rate, cache size $C$, or overflow rate.
\end{enumerate}
\end{proposition}
\begin{proof}[Proof sketch]
(1) CUDA stream ordering enforces $\texttt{K3.5} \prec \texttt{K3.6} \prec \texttt{K4-offload}$. In Pass~1, every hit slot $s$ receives $\texttt{slot\_tick} = t$. In Pass~2, a slot $v$ is chosen only if $\texttt{slot\_tick}[v] < t$ and is immediately stamped with $t$, preventing both eviction of Pass-1 hits and double allocation of $v$ to two misses in the same step. Hence all destination slots in $Q$ are pairwise disjoint, making \texttt{K3.6} embarrassingly parallel and race-free, and making \texttt{K4-offload} purely read-only.
(2) By induction on step $t$: Pass~2 clears $\texttt{leaf\_to\_slot}[m_{\mathrm{old}}] \leftarrow -1$ before installing $m$ into $v$, and because $L_h$ contains unique leaf IDs (guaranteed by \texttt{K3} compaction) and only misses enter Pass~2, $m$ had no prior slot.
(3) Every P2P leaf $m \in L_h$ is either already in slot $s$ (containing exact raw CSR vectors from an earlier promotion), freshly copied into $v$ by \texttt{K3.6}, or read directly from CPU UVA when $\texttt{p2p\_slot} = -1$. Thus \texttt{K4-offload} receives the exact same $(K, V)$ vectors as GPU-resident \method{}.
\end{proof}

\subsection{Per-Head SRAM Exact-LRU vs.\ Shared Layer-Wide Clock-LRU}
\label{sec:pool_modes}
We implement and empirically compare two pool organizations inside \methodoff{}:

\paragraph{1. Per-Head Parallel SRAM Exact-LRU (\texttt{per\_head}, default).}
Each of the $H_{\mathrm{total}} = B \cdot H_{\mathrm{kv}}$ KV heads owns an independent partition of $C_{\mathrm{head}}$ cache slots and runs its own parallel CTA in \texttt{K3.5}. For $C_{\mathrm{head}} \le 2048$ (covering up to $N \approx 650\text{k}$ at $c=20\%$), the entire \texttt{slot\_tick} array fits inside fast on-chip SRAM registers; Pass~2 finds the \emph{exact} global LRU victim in a single vectorized \texttt{tl.argmin} reduction! For $C_{\mathrm{head}} > 2048$, a chunked \texttt{large-C} kernel streams \texttt{slot\_tick} in 2048-wide tiles. Because all $H_{\mathrm{total}}$ CTAs execute concurrently across GPU SMs, \texttt{K3.5} completes in a few microseconds even at $B=16$ ($H_{\mathrm{total}}=128$).

\paragraph{2. Shared Layer-Wide Vectorized Block-Clock LRU (\texttt{shared}).}
In practice, P2P load can be skewed across heads (retrieval heads open more leaves than local heads). To let hot heads borrow slots from cold heads without adding VRAM, \texttt{shared} unifies all $C_{\mathrm{layer}} = H_{\mathrm{total}} \cdot C_{\mathrm{head}}$ slots into a single layer-wide pool indexed by $(h, m) \mapsto s \in [0, C_{\mathrm{layer}}-1]$. To avoid scanning $O(C_{\mathrm{layer}})$ entries per miss, \texttt{K3.5} advances a persistent cyclic \emph{clock hand} in vectorized 256-slot blocks, picking the minimum-timestamp unpinned slot within the first non-saturated 256-slot window. Remarkably, \texttt{K4-offload} handles both \texttt{per\_head} and \texttt{shared} with \emph{zero code duplication}: in \texttt{shared} mode, we simply pass \texttt{stride\_kch = 0} and \texttt{stride\_vch = 0} so all heads index into the flat $[1, C_{\mathrm{layer}}, B_{\max}, d]$ cache tensor.

\paragraph{Tradeoff.} As our experiments reveal (\S\ref{sec:exp_micro}, \S\ref{sec:exp_rtx5090}), \texttt{shared} modestly improves hit rate by $+2\text{--}4\%$ when $c$ is tight, but serializing all $H_{\mathrm{total}}$ heads inside a single \texttt{K3.5} CTA creates a bottleneck at high head counts ($2.0\times$ slower than parallel \texttt{per\_head} at $B=4, 128\text{k}$ on H100). Consequently, \texttt{per\_head} with appropriately sized $c \in [15\%, 20\%]$ is strictly faster end-to-end.

\subsection{Zero-Overhead Compile-Time Statistics}
\label{sec:stats}
Profiling cache behavior (hits, misses, evictions, overflows, and exact PCIe bytes transferred) is essential for tuning $c$, yet host-side logging would break CUDA Graphs. We expose a compile-time Triton flag \texttt{TRACK\_STATS: tl.constexpr}:
\begin{itemize}
    \item When \texttt{False} (production / pure-perf mode), the Triton compiler completely dead-code-eliminates all counter increments and global memory stores.
    \item When \texttt{True}, \texttt{K3.5} accumulates into a 4-element GPU \texttt{int64} tensor \texttt{[hits, misses, evictions, overflows]} with zero host synchronization; the host reads it once at the end of generation. Even when enabled, measured overhead in CUDA Graphs is only \textbf{0.0\%--0.4\%} (\S\ref{sec:exp_micro}).
\end{itemize}

\section{Zero-OOM Prefill, Immutable Online Flush, and Multi-Request Batching}
\label{sec:lifecycle}

Offloading the KV cache during decoding is useless if the system runs out of GPU memory during \emph{prefill}, stalls during \emph{online token flushing}, or spikes in VRAM when \emph{batching} multiple concurrent requests. \methodoff{} co-designs all three lifecycle stages.

\subsection{Zero-OOM Layer-Wise Exact Prefill}
\label{sec:layerwise}
Standard HuggingFace/PyTorch prefill computes all $L$ transformer layers token-chunk by token-chunk, accumulating the full $L$-layer raw KV cache in GPU VRAM before tree construction can begin. For Llama-3.1-8B at $N=128\text{k}$, this peaks at $37.4\text{--}41.6\,\text{GB}$---immediately crashing 32\,GB GPUs.

\methodoff{} inverts the loop order via \textbf{layer-wise exact prefill} (\texttt{layerwise\_prefill\_offload}):
\begin{enumerate}
    \item Maintain the hidden-state activation sequence $\mathbf{H}_{\mathrm{cpu}} \in \R^{N \times d_{\mathrm{model}}}$ in pinned host RAM ($1.0\,\text{GB}$ for $N=128\text{k}$, $d_{\mathrm{model}}=4096$, BF16).
    \item For each transformer layer $\ell = 0, \dots, L-1$:
    \begin{itemize}
        \item Stream $\mathbf{H}_{\mathrm{cpu}}$ to GPU in chunks of $W=4096$ tokens, compute $Q, K, V$ projections and RoPE~\citep{su2024roformer}, and append $(K_\ell, V_\ell)$ into a single-layer GPU buffer ($\approx 0.5\,\text{GB}$ at $128\text{k}$---just \textbf{$1/L = 1/32$} of the full KV cache!).
        \item Compute exact causal attention over the prefix $K_\ell[:, :, :t+W], V_\ell[:, :, :t+W]$ followed by the MLP block, writing updated activations back to $\mathbf{H}_{\mathrm{cpu}}$.
        \item Immediately invoke our GPU BIRCH Cholesky-QR builder on $(K_\ell, V_\ell)$, offload the CSR-packed \'Etage~C arrays directly into CPU mapped pinned UVA RAM, retain only \'Etage~B + Tier~0 + the GPU-LRU pool in VRAM, and \emph{free} $(K_\ell, V_\ell)$ before moving to layer $\ell+1$.
    \end{itemize}
\end{enumerate}

Three engineering refinements were essential to hold Llama-3.1-8B 128k well under 32\,GB VRAM:
\begin{itemize}
    \item \textbf{Native GQA-SDPA runtime probe:} Python's \texttt{inspect.signature} fails on C++ PyTorch builtins, previously causing silent fallback to \texttt{repeat\_interleave(4)} during prefill ($+2.15\,\text{GB}$ wasted VRAM per layer). A one-element runtime probe detects native \texttt{enable\_gqa=True} support directly on CUDA, cutting prefill attention memory by $4\times$.
    \item \textbf{Cross-layer shared scratch (\texttt{SharedOffloadScratch}):} All $L=32$ layers execute sequentially during decoding and share a single pre-allocated scratch workspace for routing scores, compacted P2P lists, slot maps, and Split-$K$ partials---eliminating $32\times$ duplication ($\approx 480\,\text{MB}$ saved).
    \item \textbf{Exact physical byte-fraction sizing:} Sizing $C_{\mathrm{head}}$ by Eq.~\eqref{eq:cache_sizing} rather than leaf count $M$ saves $3.85\,\text{GB}$ at 128k.
\end{itemize}
Combined, these reduce Llama-3.1-8B 128k peak prefill+decode VRAM from $41.6\,\text{GB}$ to \textbf{22.71--26.34\,GB} on RTX~5090.

\subsection{Append-Only Immutable Online Flush}
\label{sec:flush}
During long autoregressive generation, newly decoded tokens accumulate in the GPU-resident Tier~0 recent window. When the window reaches $W_{\mathrm{recent}} + F$ (e.g., $F=1024$ tokens), the oldest $F$ tokens must be flushed into the BIRCH tree. A major concern with CPU offloading is whether flushing requires pulling old leaves back from CPU RAM to merge new tokens into them, repacking CSR arrays, or invalidating live GPU-LRU entries.

\methodoff{} avoids \emph{all three} via \textbf{append-only immutable frozen leaves}. Because RoPE rotations continuously advance with token position, newly generated tokens occupy a distinct RoPE phase region relative to historical leaves anyway. Instead of mutating existing leaves:
\begin{enumerate}
    \item The $F$ flushed tokens are clustered entirely on GPU into $M_{\mathrm{new}}$ new \emph{frozen} BIRCH leaves with their own \'Etage~B multipole moments.
    \item Their raw CSR-packed $(K_{\mathrm{new}}, V_{\mathrm{new}})$ vectors are appended into pre-reserved slack capacity at the tail of the CPU pinned UVA buffer (growing the buffer only if slack is exhausted).
    \item New leaf indices $m \in [M_{\mathrm{old}}, M_{\mathrm{old}} + M_{\mathrm{new}})$ are initialized with $\texttt{leaf\_to\_slot}[h, m] = -1$.
\end{enumerate}
Because existing leaf IDs $0 \le m < M_{\mathrm{old}}$ and their CSR offsets never change, \textbf{zero vectors are fetched back from CPU, zero CSR repacking occurs, and 100\% of live GPU-LRU slots remain valid}. As verified in \S\ref{sec:exp_parity}, post-flush numerical parity is exact (\texttt{max\_diff = 0.000000}) with \texttt{LRU preserved = True}.

\subsection{Multi-Request Batched Serving (\texttt{merge\_batch})}
\label{sec:batching}
In production LLM serving, a GPU simultaneously decodes $B$ independent user requests, each with its own private long context (no shared prefix assumed). Rather than looping over requests sequentially (which underutilizes GPU weights and Tensor Cores), \methodoff{} fuses $B$ independently prefilled \texttt{OffloadedBirchLayerIndex} instances layer-by-layer into a single batched index with $H_{\mathrm{total}} = B \cdot H_{\mathrm{kv}}$ virtual KV heads:
\begin{itemize}
    \item \textbf{Zero-overshoot layer-by-layer merge:} For each layer $\ell$, \texttt{merge\_batch} pads \'Etage~B metadata to $\max_b M_b$, concatenates CPU UVA pointers/buffers into a single unified mapped host buffer, allocates the combined GPU-LRU pool, and \emph{immediately releases} the per-request input tensors for layer $\ell$. Because each request's individual GPU-LRU pool is deferred until merge time, post-merge memory shows \textbf{$\text{VRAM}_{\mathrm{peak}} = \text{VRAM}_{\mathrm{cur}}$} even at $1\text{M}$ cumulative tokens ($64.74\,\text{GB}$ at $B=8\times 128\text{k}$, $68.53\,\text{GB}$ at $B=16\times 64\text{k}$).
    \item \textbf{Adaptive Split-$K$ saturation:} To keep all GPU SMs busy across varying batch sizes while preserving Split-$K$ reduction compatibility, \texttt{\_auto\_splits} targets $\ge 256$ CTAs while guaranteeing $S \ge 2$ even at $B=16$ ($H_{\mathrm{total}}=128 \Rightarrow S=2$, 256 CTAs).
    \item \textbf{Eliminating PyTorch/cuDNN dynamic-length decode stalls:} On Hopper (H100 NVL, PyTorch~2.11 / cuDNN~9), passing a growing dummy KV cache into HuggingFace's \texttt{forward()} triggers per-step cuDNN SDPA autotuning stalls measured at \textbf{304.25\,ms/call} (vs.\ \textbf{1.59\,ms/call} with \texttt{enable\_cudnn\_sdp(False)}---a $191\times$ slowdown!). \methodoff{} intercepts \texttt{k\_proj}/\texttt{v\_proj}/\texttt{q\_proj}/\texttt{o\_proj} directly and calls the model with \texttt{use\_cache=False}, keeping cuDNN SDPA enabled during prefill (preserving $5\text{--}7\times$ faster prefill: $22.2\,\text{s/req}$ at 64k, $52.5\,\text{s/req}$ at 128k) while completely eliminating cuDNN decode stalls.
\end{itemize}

\section{Experimental Evaluation}
\label{sec:experiments}

We evaluate \methodoff{} on two distinct GPU tiers:
\begin{itemize}
    \item \textbf{Workstation GPU:} NVIDIA GeForce RTX~5090 (Blackwell \texttt{sm\_120}, 31.35\,GiB GDDR7, 170 SMs, PyTorch~2.10+, Triton~3.9).
    \item \textbf{Datacenter GPU:} NVIDIA H100~NVL (Hopper \texttt{sm\_90}, 93.09\,GiB HBM3, 132 SMs, PyTorch~2.11+cu128, Triton~3.6).
\end{itemize}
We test two GQA LLM architectures in BF16 with zero model retraining: \textbf{Llama-3.1-8B-Instruct} ($L=32, H_{\mathrm{kv}}=8, G=4$, native 128k)~\citep{dubey2024llama3} and \textbf{Qwen2.5-7B-Instruct} ($L=28, H_{\mathrm{kv}}=4, G=7$, extended to 64k via YaRN~\citep{peng2024yarn})~\citep{qwen2025qwen25}. Benchmarks cover multi-needle RULER retrieval~\citep{hsieh2024ruler} (3 distinct needles per request, $3B$ independent needles in batched serving) and held-out literary prose perplexity on \emph{Moby Dick} (256 unseen tokens after 128k prefill). All raw logs are archived in the repository.

\subsection{Numerical Parity and Correctness Verification}
\label{sec:exp_parity}
Running our verification suite (\texttt{benchmark\_offload.py}) on both RTX~5090 and H100~NVL confirms Proposition~\ref{prop:racefree} across all corner cases:
\begin{itemize}
    \item \textbf{GPU-resident parity ($N=16\text{k}$, FP16):} Across UVA normal ($c=10\%$), tiny-cache stress overflow ($C=3 < n_{\mathrm{p2p}}$), zero-cache ($C=0$), explicit DMA, large-cache ($C=2200 > 2048$), and both \texttt{per\_head} and \texttt{shared} pools, maximum output deviation from 100\% GPU \method{} is $\le \mathbf{6.1 \times 10^{-5}}$ (single FP16 ULP).
    \item \textbf{Append-only online flush:} Flushing $F=1024$ tokens expands leaf counts (e.g., $[138,138,139,139] \to [169,175,172,173]$) with \texttt{post-flush max\_diff = 0.000000} and \texttt{LRU preserved = True}.
    \item \textbf{Layer-wise prefill \& \texttt{merge\_batch}:} 4-layer layer-wise prefill matches full-GPU prefill within BF16 precision (\texttt{max\_KV\_diff = 0.00195}); $B=4$ \texttt{merge\_batch} matches single-request execution with \texttt{diff = 0.000000} for both pool modes.
    \item \textbf{End-to-end distributional fidelity:} On Llama-3.1-8B 64k RULER (RTX~5090), offloaded \methodoff{} matches Exact SDPA with \textbf{3/3} needles, teacher-forced $\text{PPL} = \mathbf{1.352\text{--}1.353}$ (exact $1.353$), $\text{KL} = \mathbf{0.0006}$, and \textbf{99.0\%} Top-1 token agreement.
\end{itemize}

\subsection{Isolated CUDA-Graph Micro-Benchmarks: UVA vs.\ DMA}
\label{sec:exp_micro}

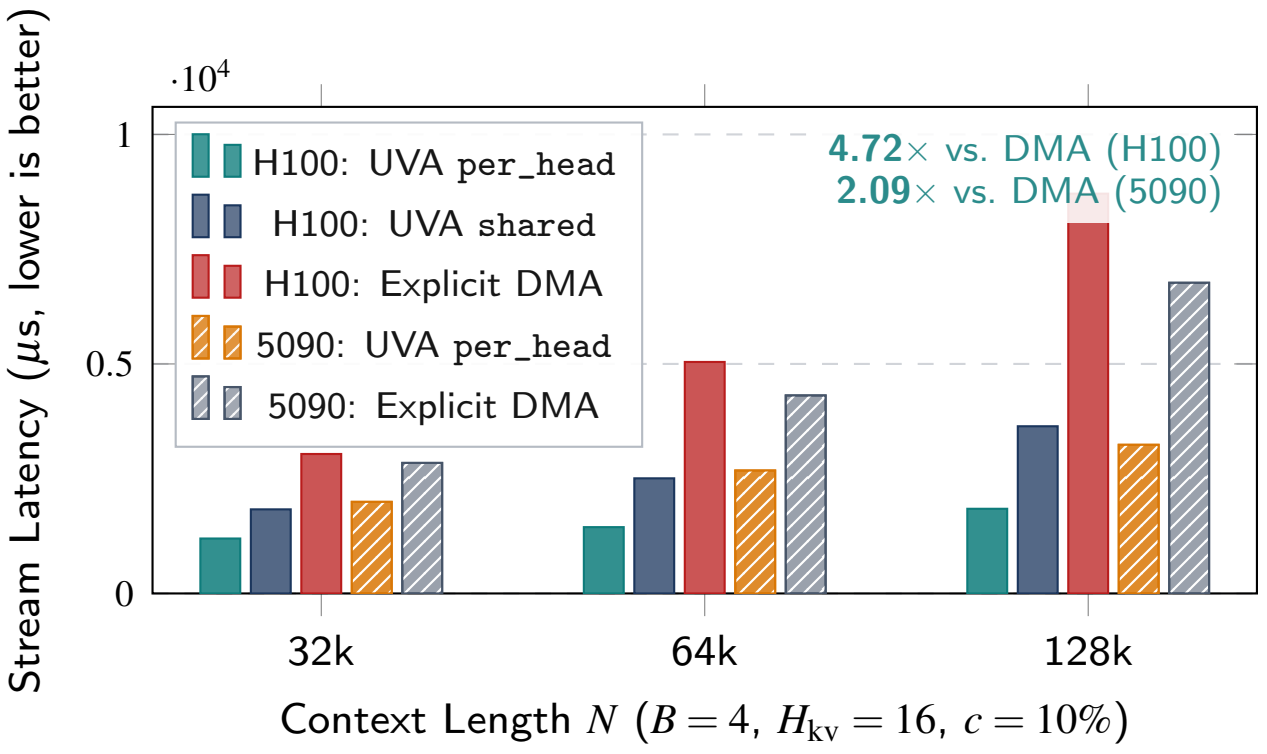
\begin{figure*}[t]
\centering
\begin{subfigure}[t]{0.49\textwidth}
\centering
\begin{tikzpicture}
\begin{axis}[
    width=\linewidth,
    height=4.8cm,
    ybar=2pt,
    bar width=7.5pt,
    enlarge x limits=0.22,
    ylabel={Stream Latency ($\mu$s, lower is better)},
    ylabel style={font=\sffamily\footnotesize},
    xlabel={Context Length $N$ ($B=4$, $H_{\mathrm{kv}}=16$, $c=10\%$)},
    xlabel style={font=\sffamily\footnotesize},
    symbolic x coords={32k, 64k, 128k},
    xtick=data,
    xticklabel style={font=\sffamily\footnotesize},
    yticklabel style={font=\sffamily\scriptsize},
    ymin=0, ymax=10600,
    ymajorgrids=true,
    grid style={dashed, slatec!25},
    legend style={at={(0.02,0.97)}, anchor=north west, font=\sffamily\scriptsize, fill=white, fill opacity=0.92, draw=slatec!40, legend columns=1},
]
\addplot[fill=tealc!85, draw=tealc] coordinates {(32k, 1196.6) (64k, 1444.5) (128k, 1844.4)};
\addplot[fill=navy!75, draw=navy] coordinates {(32k, 1831.8) (64k, 2507.8) (128k, 3642.1)};
\addplot[fill=crimsonc!75, draw=crimsonc] coordinates {(32k, 3038.0) (64k, 5042.9) (128k, 8709.2)};
\addplot[fill=amberc!85, draw=amberc, postaction={pattern=north east lines, pattern color=white}] coordinates {(32k, 1995.1) (64k, 2678.2) (128k, 3238.1)};
\addplot[fill=slatec!55, draw=slatec, postaction={pattern=north east lines, pattern color=white}] coordinates {(32k, 2843.4) (64k, 4313.7) (128k, 6767.9)};

\legend{H100: UVA \texttt{per\_head}, H100: UVA \texttt{shared}, H100: Explicit DMA, 5090: UVA \texttt{per\_head}, 5090: Explicit DMA}

\node[font=\sffamily\scriptsize, color=tealc, anchor=north east, align=right, fill=white, fill opacity=0.88, inner sep=2pt]
  at (rel axis cs:0.98, 0.97) {\textbf{4.72$\times$} vs.\ DMA (H100)\\\textbf{2.09$\times$} vs.\ DMA (5090)};
\end{axis}
\end{tikzpicture}
\caption{Zero-copy UVA vs.\ explicit batched H2D DMA ($B=4$).}
\end{subfigure}
\hfill
\begin{subfigure}[t]{0.49\textwidth}
\centering
\begin{tikzpicture}
\begin{axis}[
    width=0.88\linewidth,
    height=4.8cm,
    xlabel={GPU-LRU Cache Fraction $c$ ($B=1$, $N=128\text{k}$, RTX~5090)},
    xlabel style={font=\sffamily\footnotesize},
    ylabel={Latency ($\mu$s)},
    ylabel style={font=\sffamily\footnotesize, color=navy},
    xmin=-1.5, xmax=21.5,
    xtick={0, 5, 10, 20},
    xticklabels={$0\%$\\($11.6\times$), $5\%$\\($7.5\times$), $10\%$\\($5.5\times$), $20\%$\\($3.6\times$)},
    xticklabel style={font=\sffamily\scriptsize, align=center},
    yticklabel style={font=\sffamily\scriptsize, color=navy},
    ymin=0, ymax=1650,
    ymajorgrids=true,
    grid style={dashed, slatec!25},
    axis y line*=left,
]
\addplot[color=navy, very thick, mark=*, mark size=2.2pt] coordinates {
    (0, 1391.3) (5, 1019.4) (10, 617.9) (20, 118.8)
};
\label{plt:warm}
\addplot[color=amberc, thick, dashed, mark=square*, mark size=2pt] coordinates {
    (0, 1379.6) (5, 1033.0) (10, 674.2) (20, 238.3)
};
\label{plt:stream}
\addplot[color=slatec, dotted, thick, domain=-1.5:21.5] {59.6};
\node[font=\sffamily\scriptsize, color=slatec, anchor=south west, fill=white, fill opacity=0.8, inner sep=1pt] at (axis cs:3.2, 72) {100\% GPU Graph: 59.6\,$\mu$s};
\node[font=\sffamily\bfseries\scriptsize, color=navy, anchor=south east] at (axis cs:20.2, 260) {118.8\,$\mu$s};
\end{axis}
\begin{axis}[
    width=0.88\linewidth,
    height=4.8cm,
    xmin=-1.5, xmax=21.5,
    ymin=0, ymax=110,
    ylabel={LRU Hit Rate (\%)},
    ylabel style={font=\sffamily\footnotesize, color=tealc},
    yticklabel style={font=\sffamily\scriptsize, color=tealc},
    axis y line*=right,
    axis x line=none,
    legend style={at={(0.46,0.97)}, anchor=north, font=\sffamily\scriptsize, fill=white, fill opacity=0.92, draw=slatec!40},
]
\addlegendimage{/pgfplots/refstyle=plt:warm}\addlegendentry{Warm ($\mu$s)}
\addlegendimage{/pgfplots/refstyle=plt:stream}\addlegendentry{Stream ($\mu$s)}
\addplot[color=tealc, very thick, mark=triangle*, mark size=2.5pt] coordinates {
    (0, 0.0) (5, 27.8) (10, 55.3) (20, 92.4)
};
\addlegendentry{LRU Hit Rate (\%)}
\node[font=\sffamily\bfseries\scriptsize, color=tealc, anchor=south east] at (axis cs:20.5, 95) {92.4\%};
\end{axis}
\end{tikzpicture}
\caption{LRU cache fraction $c$ vs.\ latency, hit rate \& VRAM reduction.}
\end{subfigure}
\caption{\textbf{Isolated CUDA-Graph offload micro-benchmarks} (Qwen2.5-7B layer, $d=128$). (a)~Zero-copy UVA with parallel \texttt{per\_head} SRAM Exact-LRU outperforms both serial \texttt{shared} Clock-LRU ($1.97\times$) and explicit batched DMA ($2.09\times$ on RTX~5090, $4.72\times$ on H100~NVL at $128\text{k}$). (b)~Sweeping $c$ from $0\%$ ($11.56\times$ KV VRAM reduction) to $20\%$ ($3.62\times$ reduction) raises hit rate to $92.4\%$ and slashes warm decode latency by $11.7\times$ ($1391 \to 118.8\,\mu$s).}
\label{fig:uva_dma}
\end{figure*}

Table~\ref{tab:micro} and Figure~\ref{fig:uva_dma} report isolated CUDA-Graph decode latencies for one Qwen2.5-7B layer ($H_{\mathrm{kv}}=4, G=7, d=128$) across $N \in \{32\text{k}, 64\text{k}, 128\text{k}\}$ and $B \in \{1, 4\}$ under two access patterns: \emph{Warm} (temporally drifting queries matching realistic autoregressive decoding) and \emph{Stream} (higher query drift stressing miss handling). Key takeaways:
\begin{enumerate}
    \item \textbf{Zero-copy UVA dominates explicit DMA:} At $c=10\%$ with identical hit rates and PCIe transfer volumes, zero-copy UVA (\texttt{per\_head}) is \textbf{1.62$\times$--2.44$\times$} faster than explicit batched H2D DMA on RTX~5090 ($460\text{--}674\,\mu\text{s}$ vs.\ $743\text{--}1643\,\mu\text{s}$ at $B=1$; $3238\,\mu\text{s}$ vs.\ $6768\,\mu\text{s}$ at $B=4, 128\text{k}$) and \textbf{3.75$\times$--4.72$\times$} faster on H100~NVL ($1844\,\mu\text{s}$ vs.\ $8709\,\mu\text{s}$ at $B=4, 128\text{k}$). Even shared-pool UVA outperforms DMA by $2.39\times\text{--}2.40\times$ on H100.
    \item \textbf{Parallel \texttt{per\_head} beats serial \texttt{shared} by up to 2.0$\times$:} On H100~NVL at $c=10\%$, running $H_{\mathrm{total}}$ parallel SRAM Exact-LRU CTAs outperforms the single-CTA shared Clock-LRU pool by $1.56\times$ at $B=1, 128\text{k}$ ($586.9\,\mu\text{s}$ vs.\ $917.1\,\mu\text{s}$) and \textbf{1.97$\times$} at $B=4, 128\text{k}$ ($1844.4\,\mu\text{s}$ vs.\ $3642.1\,\mu\text{s}$).
    \item \textbf{Massive VRAM savings \& 92\% warm hit rates:} KV VRAM shrinks by \textbf{3.5$\times$--3.7$\times$} at $c=20\%$, \textbf{5.2$\times$--5.6$\times$} at $c=10\%$, and up to \textbf{11.67$\times$} at $c=0\%$. At $c=20\%, 128\text{k}$, hit rate reaches \textbf{92.2\%--92.4\%}, dropping warm RTX~5090 latency to \textbf{118.8\,$\mu$s} ($B=1$) and \textbf{300.4\,$\mu$s} ($B=4$).
    \item \textbf{Zero-overhead statistics:} Enabling \texttt{TRACK\_STATS} adds $\mathbf{0.0\%\text{--}0.4\%}$ latency ($412.1 \to 413.1\,\mu\text{s}$ on RTX~5090; $795.6 \to 798.3\,\mu\text{s}$ on H100).
\end{enumerate}

\begin{table*}[t]
\centering
\caption{\textbf{Isolated CUDA-Graph offload micro-benchmarks} (one Qwen2.5-7B layer, $H_{\mathrm{kv}}=4, G=7, d=128$, 64 decode steps). \texttt{PH} = parallel per-head SRAM Exact-LRU; \texttt{SH} = shared layer-wide Block-Clock LRU. \texttt{TRACK\_STATS=ON} overhead is $\le 0.4\%$ across all rows. Zero-copy UVA outperforms explicit batched DMA by up to \textbf{2.44$\times$} on RTX~5090 and \textbf{4.72$\times$} on H100~NVL.}
\label{tab:micro}
\scriptsize
\setlength{\tabcolsep}{4.2pt}
\begin{tabular}{llcccccccc}
\toprule
\textbf{GPU} & \textbf{Workload} & \textbf{Mode ($c$)} & \textbf{GPU KV} & \textbf{CPU KV} & \textbf{VRAM Red.} & \textbf{Hit\%} & \textbf{PCIe/step} & \textbf{Warm ($\mu$s)} & \textbf{Stream ($\mu$s)} \\
\midrule
\multirow{9}{*}{\textbf{RTX 5090}}
 & \multirow{4}{*}{$B=1, 64\text{k}$ \,(GPU: $42.9\,\mu$s)}
   & UVA \texttt{PH} ($c=0\%$)   & 13.4\,MB & 125.6\,MB & 10.39$\times$ & 0.0\%  & 26.0\,MB & 779.8 & 804.3 \\
 & & UVA \texttt{PH} ($c=10\%$)  & 26.6\,MB & 125.6\,MB & 5.22$\times$  & 46.0\% & 14.0\,MB & \textbf{412.1} & \textbf{486.6} \\
 & & UVA \texttt{PH} ($c=20\%$)  & 39.8\,MB & 125.6\,MB & 3.50$\times$  & \textbf{85.6\%} & \textbf{3.7\,MB} & \textbf{76.0} & \textbf{197.1} \\
 & & DMA \texttt{PH} ($c=10\%$)  & 26.6\,MB & 125.6\,MB & 5.22$\times$  & 46.2\% & 14.0\,MB & N/A   & 1029.9 \\
\cmidrule(lr){2-10}
 & \multirow{4}{*}{$B=1, 128\text{k}$ (GPU: $59.6\,\mu$s)}
   & UVA \texttt{PH} ($c=0\%$)   & 24.0\,MB & 253.4\,MB & \textbf{11.56$\times$} & 0.0\%  & 43.2\,MB & 1391.3 & 1379.6 \\
 & & UVA \texttt{PH} ($c=10\%$)  & 50.4\,MB & 253.4\,MB & 5.51$\times$  & 55.3\% & 19.3\,MB & \textbf{617.9} & \textbf{674.2} \\
 & & UVA \texttt{PH} ($c=20\%$)  & 76.6\,MB & 253.4\,MB & 3.62$\times$  & \textbf{92.4\%} & \textbf{3.3\,MB} & \textbf{118.8} & \textbf{238.3} \\
 & & DMA \texttt{PH} ($c=10\%$)  & 50.4\,MB & 253.4\,MB & 5.51$\times$  & 55.3\% & 19.3\,MB & N/A   & 1643.0 \\
\cmidrule(lr){2-10}
 & $B=4, 128\text{k}$ (GPU: $186.0\,\mu$s)
   & UVA \texttt{PH} / DMA ($10\%$) & 199.6\,MB & 1014\,MB & 5.56$\times$ & 55.4\% & 76.6\,MB & 2740.5 & \textbf{3238} / 6768 \\
\midrule
\multirow{8}{*}{\textbf{H100 NVL}}
 & \multirow{4}{*}{$B=1, 128\text{k}$ (GPU: $103.7\,\mu$s)}
   & UVA \texttt{SH} ($c=0\%$)   & 24.1\,MB & 253.4\,MB & 11.50$\times$ & 0.0\%  & 42.8\,MB & 886.2 & 898.0 \\
 & & UVA \texttt{PH} ($c=10\%$)  & 49.5\,MB & 253.4\,MB & 5.61$\times$  & 53.9\% & 19.7\,MB & \textbf{531.1} & \textbf{586.9} \\
 & & UVA \texttt{SH} ($c=10\%$)  & 49.5\,MB & 253.4\,MB & 5.61$\times$  & 53.4\% & 19.9\,MB & 795.6 & 917.1 \\
 & & DMA \texttt{SH} ($c=10\%$)  & 49.5\,MB & 253.4\,MB & 5.61$\times$  & 53.5\% & 19.9\,MB & N/A   & 2198.9 \\
\cmidrule(lr){2-10}
 & \multirow{4}{*}{$B=4, 128\text{k}$ (GPU: $145.3\,\mu$s)}
   & UVA \texttt{PH} ($c=10\%$)  & 197.0\,MB & 1014\,MB & 5.63$\times$  & 53.7\% & 80.7\,MB & \textbf{1677.5} & \textbf{1844.4} \\
 & & UVA \texttt{SH} ($c=10\%$)  & 196.9\,MB & 1014\,MB & 5.63$\times$  & 52.4\% & 82.9\,MB & 3188.5 & 3642.1 \\
 & & UVA \texttt{SH} ($c=20\%$)  & 298.4\,MB & 1014\,MB & 3.72$\times$  & \textbf{92.2\%} & \textbf{13.7\,MB} & \textbf{1666.4} & 2247.2 \\
 & & DMA \texttt{SH} ($c=10\%$)  & 196.9\,MB & 1014\,MB & 5.63$\times$  & 52.4\% & 82.9\,MB & N/A   & 8709.2 \\
\bottomrule
\end{tabular}
\end{table*}

\subsection{Unlocking 128k Contexts on a \texorpdfstring{32\,GB}{32 GB} Consumer GPU}
\label{sec:exp_rtx5090}

\begin{figure}[t]
\centering
\begin{tikzpicture}
\begin{axis}[
    width=\linewidth,
    height=4.8cm,
    ybar stacked,
    bar width=16pt,
    enlarge x limits=0.14,
    ylabel={Peak GPU VRAM (GB)},
    ylabel style={font=\sffamily\footnotesize},
    symbolic x coords={64k Ex, 64k Off, 128k Ex, 128k RUL, 128k MD},
    xticklabels={64k\\Exact, 64k\\Offload, 128k\\Exact, 128k\\RULER, 128k\\\emph{Moby Dick}},
    xtick=data,
    xticklabel style={font=\sffamily\scriptsize, align=center},
    yticklabel style={font=\sffamily\scriptsize},
    ymin=0, ymax=49,
    ymajorgrids=true,
    grid style={dashed, slatec!25},
    legend style={at={(0.5,1.03)}, anchor=south, font=\sffamily\scriptsize, fill=white, draw=slatec!40, legend columns=3, column sep=4pt},
]
\addplot[fill=slatec!55, draw=slatec] coordinates {
    (64k Ex, 15.0) (64k Off, 15.0) (128k Ex, 15.0) (128k RUL, 15.0) (128k MD, 15.0)
};
\addplot[fill=crimsonc!60, draw=crimsonc] coordinates {
    (64k Ex, 14.1) (64k Off, 0) (128k Ex, 26.6) (128k RUL, 0) (128k MD, 0)
};
\addplot[fill=tealc!80, draw=tealc] coordinates {
    (64k Ex, 0) (64k Off, 4.0) (128k Ex, 0) (128k RUL, 7.45) (128k MD, 3.73)
};
\addplot[fill=navy!80, draw=navy] coordinates {
    (64k Ex, 0) (64k Off, 0.81) (128k Ex, 0) (128k RUL, 1.56) (128k MD, 1.58)
};
\addplot[fill=amberc!70, draw=amberc] coordinates {
    (64k Ex, 0) (64k Off, 1.49) (128k Ex, 0) (128k RUL, 2.33) (128k MD, 2.40)
};

\legend{Weights, Full KV (Exact), Tier0+\'EtageB, GPU-LRU, Prefill/Work}

\draw[crimsonc, very thick, dashed] ({rel axis cs:0,0}|-{axis cs:64k Ex,31.35}) -- ({rel axis cs:1,0}|-{axis cs:64k Ex,31.35});
\node[font=\sffamily\bfseries\scriptsize, color=crimsonc, anchor=south east, fill=white, fill opacity=0.90, inner sep=1.5pt] at (rel axis cs:0.99, 0.655) {Limit: 31.35\,GiB};

\node[font=\sffamily\bfseries\scriptsize, color=crimsonc, anchor=south] at (axis cs:128k Ex, 42.0) {OOM (41.6)};
\node[font=\sffamily\bfseries\scriptsize, color=navy, anchor=south] at (axis cs:64k Off, 21.8) {21.3};
\node[font=\sffamily\bfseries\scriptsize, color=navy, anchor=south] at (axis cs:128k RUL, 26.8) {26.3};
\node[font=\sffamily\bfseries\scriptsize, color=tealc, anchor=south] at (axis cs:128k MD, 23.2) {\textbf{22.7\,GB}};
\end{axis}
\end{tikzpicture}
\caption{\textbf{Unlocking 128k Llama-3.1-8B on a 32\,GB RTX~5090.} Full-GPU 128k prefill+decode requires $41.6\,\text{GB}$ (OOM). Layer-wise exact prefill + CPU-UVA offload holds peak VRAM to \textbf{26.3\,GB} on RULER (3/3 needles) and \textbf{22.7\,GB} on \emph{Moby Dick} (\textbf{45.5\,tok/s}, \textbf{84.6\%} LRU hit, $\text{PPL}=12.463$).}
\label{fig:rtx5090}
\end{figure}
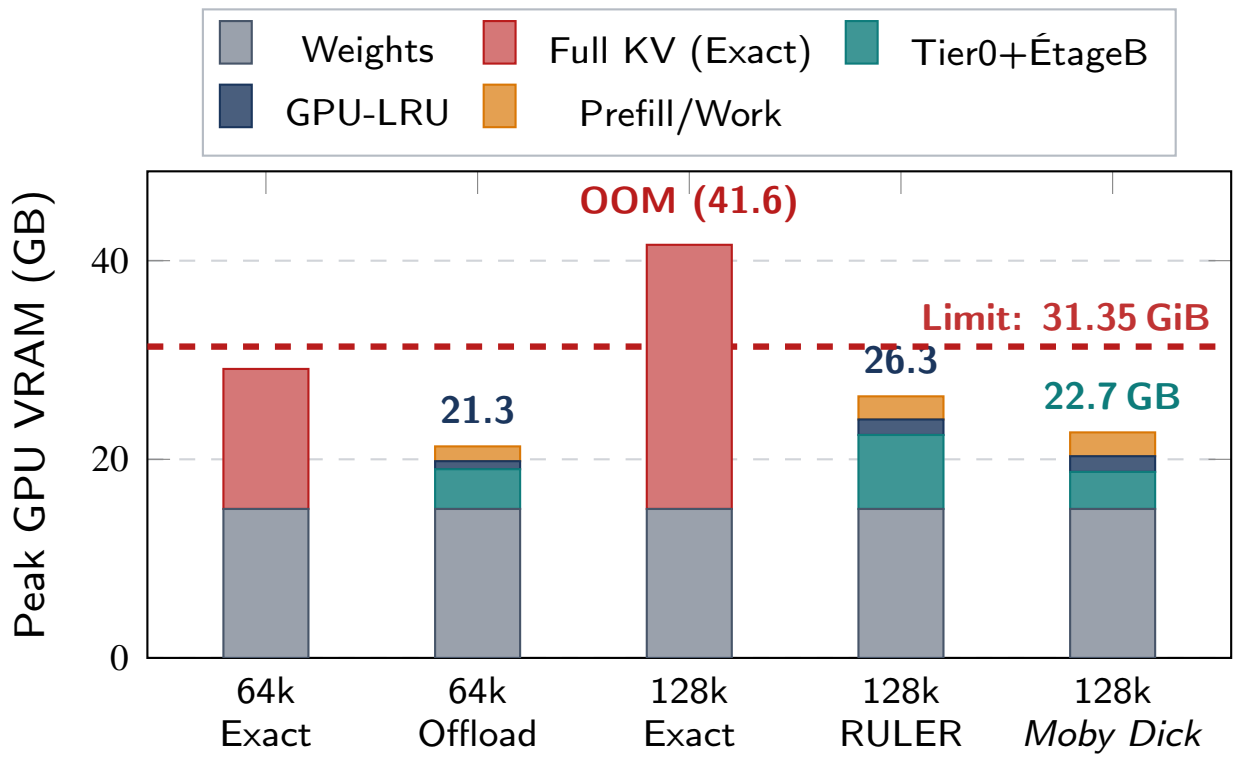

Table~\ref{tab:rtx5090} and Figure~\ref{fig:rtx5090} summarize end-to-end decoding on the 32\,GB RTX~5090. Three results stand out:
\begin{itemize}
    \item \textbf{64k RULER faster than Full-GPU Exact in 7.8\,GB less VRAM:} Offloaded Llama-3.1-8B (\texttt{per\_head}, $c=10\%$) runs in \textbf{21.3\,GB} VRAM (vs.\ $29.1\,\text{GB}$ full-GPU) at \textbf{27.4\,ms/tok}---slightly \emph{faster} than full-GPU Exact SDPA ($28.4\,\text{ms/tok}$) while preserving exact perplexity ($1.352$ vs.\ $1.353$), $\text{KL}=0.0006$, and 3/3 needles.
    \item \textbf{128k \emph{Moby Dick} at 45.5\,tok/s inside 22.7\,GB:} Full-GPU 128k Llama-3.1-8B requires $37.4\,\text{GB}$ VRAM (immediate OOM on 32\,GB). With layer-wise prefill ($111.1\,\text{s}$ total) and compact multipole clustering ($r_{\mathrm{scale}}=1.60, \tau_{\mathrm{p2p}}=0.015, c=10\%$), \methodoff{} peaks at just \textbf{22.71\,GB} VRAM ($5.32\,\text{GB}$ GPU KV: $0.47\,\text{GB}$ Tier~0, $3.26\,\text{GB}$ \'Etage~B, $1.58\,\text{GB}$ LRU; $15.75\,\text{GB}$ on CPU), achieving an \textbf{84.6\%} LRU hit rate, only \textbf{29.3\,MB/tok} of PCIe traffic, \textbf{22.0\,ms/tok} (\textbf{45.5\,tok/s}, $22.3\,\text{ms/tok}$ with stats), and held-out perplexity \textbf{12.463} (matching the H100 exact baseline of $12.491$~\citep{bramas2026treecodeattention}).
    \item \textbf{128k RULER \& 262k Batched Qwen2.5-7B:} On 128k RULER ($41.6\,\text{GB}$ full-GPU OOM), \methodoff{} runs in \textbf{26.34\,GB} peak VRAM with \textbf{3/3} needles at \textbf{36.2\,ms/tok} (\texttt{per\_head}, $52.0\%$ hit; \texttt{shared} raises hit rate to $55.8\%$ at $44.2\,\text{ms/tok}$). Furthermore, on Qwen2.5-7B, RTX~5090 serves \textbf{262k cumulative tokens} across $B=8\times 32\text{k}$ (\textbf{24/24} needles, $21.55\,\text{GB}$ peak, $59.6\,\text{tok/s}$) and $B=4\times 64\text{k}$ (\textbf{12/12} needles, $20.44\,\text{GB}$ peak, $47.0\,\text{tok/s}$). Notably, our \texttt{TRACK\_STATS} diagnostic immediately explained the higher PCIe traffic on Qwen2.5-7B ($134\text{--}194\,\text{MB/tok}$): because \texttt{P2P} ($9.3\text{--}11.3\%$) approached or exceeded $c=10\%$, overflow accesses dominated---guiding us to set $c \in [15\%, 20\%]$ with \texttt{per\_head} for H100 scaling.
\end{itemize}

\begin{table*}[t]
\centering
\caption{\textbf{End-to-end 32\,GB RTX~5090 evaluation} (BF16). Full-GPU Llama-3.1-8B 128k requires 37.4--41.6\,GB (OOM on 32\,GB). \methodoff{} unlocks 128k decoding in 22.7--26.3\,GB and 262k batched serving in 20.4--21.6\,GB.}
\label{tab:rtx5090}
\scriptsize
\setlength{\tabcolsep}{4pt}
\begin{tabular}{llcccccccc}
\toprule
\textbf{Model \& Workload} & \textbf{Config (Pool, $c$)} & \textbf{Peak VRAM} & \textbf{CPU KV} & \textbf{Latency} & \textbf{Agg.\ Tput} & \textbf{LRU Hit} & \textbf{PCIe/tok} & \textbf{Needles / PPL} \\
\midrule
\multirow{3}{*}{Llama-3.1-8B, 64k RULER}
 & Exact SDPA (Full GPU)         & 29.1\,GB & 0\,GB    & 28.2--28.4\,ms & 35.5\,tok/s & ---    & 0\,MB     & 3/3 \,(PPL 1.353) \\
 & Offload \texttt{PH} ($10\%$)  & \textbf{21.3\,GB} & 7.66\,GB & \textbf{27.4\,ms} & \textbf{36.5\,tok/s} & 41.8\% & 205.2\,MB & \textbf{3/3} (PPL \textbf{1.352}, KL \textbf{0.0006}) \\
 & Offload \texttt{SH} ($10\%$)  & \textbf{21.3\,GB} & 7.66\,GB & 38.6\,ms & 25.9\,tok/s & 43.9\% & 195.5\,MB & \textbf{3/3} (PPL 1.358, KL 0.0007) \\
\midrule
\multirow{3}{*}{Llama-3.1-8B, 128k RULER}
 & Exact SDPA (Full GPU)         & \textcolor{crimsonc}{\textbf{OOM} (41.6\,GB)} & 0\,GB & --- & --- & --- & --- & --- \\
 & Offload \texttt{PH} ($10\%$)  & \textbf{26.34\,GB} & 15.49\,GB & \textbf{36.2\,ms}$^\dagger$ & \textbf{27.6\,tok/s} & 52.0\% & 221.7\,MB & \textbf{3/3} \\
 & Offload \texttt{SH} ($10\%$)  & \textbf{26.35\,GB} & 15.49\,GB & 44.2\,ms & 22.6\,tok/s & 55.8\% & 201.5\,MB & \textbf{3/3} \\
\midrule
\multirow{2}{*}{Llama-3.1-8B, 128k \emph{Moby Dick}}
 & Exact SDPA (Full GPU)         & \textcolor{crimsonc}{\textbf{OOM} (37.4\,GB)} & 0\,GB & --- & --- & --- & --- & (H100 exact PPL 12.491) \\
 & Offload \texttt{PH} ($10\%$)  & \textbf{22.71\,GB} & 15.75\,GB & \textbf{22.0\,ms} & \textbf{45.5\,tok/s} & \textbf{84.6\%} & \textbf{29.3\,MB} & \textbf{PPL 12.463} (stats: 22.3\,ms) \\
\midrule
Qwen2.5-7B, $B=8\times 32\text{k}$ (262k)
 & Offload \texttt{SH} ($10\%$)  & \textbf{21.55\,GB} & 13.21\,GB & 134.3\,ms & 59.6\,tok/s & 24.6\% & 134.0\,MB & \textbf{24/24} (100\%) \\
Qwen2.5-7B, $B=4\times 64\text{k}$ (262k)
 & Offload \texttt{SH} ($10\%$)  & \textbf{20.44\,GB} & 13.51\,GB & 85.0\,ms  & 47.0\,tok/s & 34.6\% & 193.6\,MB & \textbf{12/12} (100\%) \\
\bottomrule
\multicolumn{9}{p{0.96\textwidth}}{\scriptsize $^\dagger$Warmed steady-state run (\texttt{stats} log); first cold-JIT run took 58.7\,ms/tok. \emph{Moby Dick} evaluated over 256 unseen held-out ground-truth tokens.}
\end{tabular}
\end{table*}

\subsection{Scaling to 1 Million Cumulative Tokens on \texorpdfstring{1$\times$}{1x} H100~NVL}
\label{sec:exp_h100}

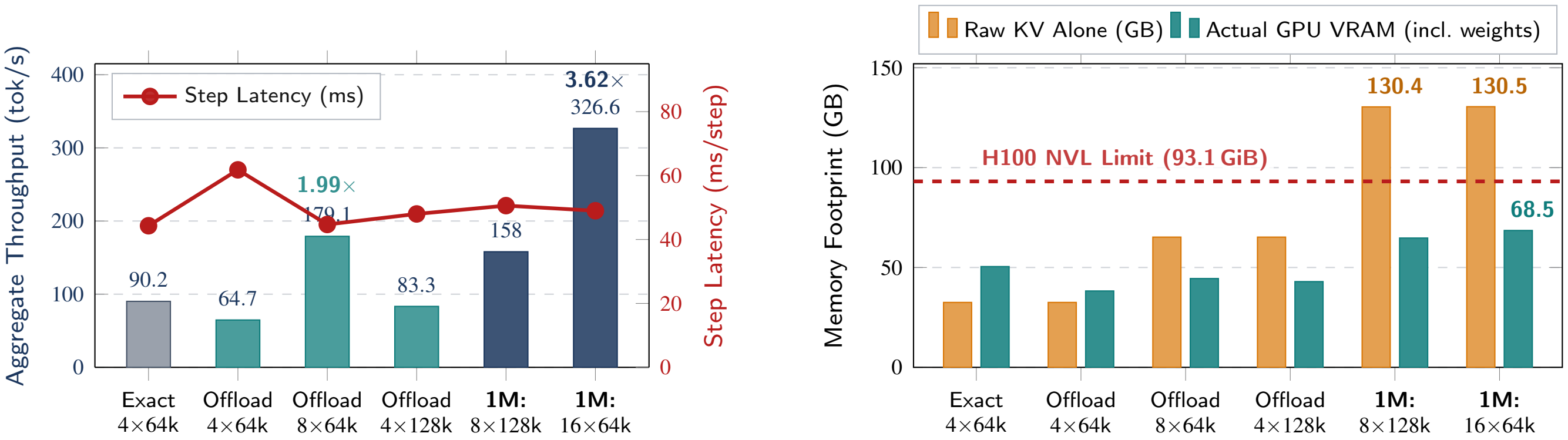
\begin{figure*}[t]
\centering
\begin{subfigure}[t]{0.49\textwidth}
\centering
\begin{tikzpicture}
\begin{axis}[
    width=0.88\linewidth,
    height=5.0cm,
    ybar,
    bar width=14pt,
    bar shift=0pt,
    enlarge x limits=0.12,
    ylabel={Aggregate Throughput (tok/s)},
    ylabel style={font=\sffamily\footnotesize, color=navy},
    symbolic x coords={Ex 4x64k, Off 4x64k, Off 8x64k, Off 4x128k, Off 8x128k, Off 16x64k},
    xticklabels={Exact\\$4{\times}64\text{k}$, Offload\\$4{\times}64\text{k}$, Offload\\$8{\times}64\text{k}$, Offload\\$4{\times}128\text{k}$, \textbf{1M:}\\$8{\times}128\text{k}$, \textbf{1M:}\\$16{\times}64\text{k}$},
    xtick={Ex 4x64k, Off 4x64k, Off 8x64k, Off 4x128k, Off 8x128k, Off 16x64k},
    xticklabel style={font=\sffamily\scriptsize, align=center},
    yticklabel style={font=\sffamily\scriptsize, color=navy},
    ymin=0, ymax=415,
    ymajorgrids=true,
    grid style={dashed, slatec!25},
    axis y line*=left,
    nodes near coords,
    nodes near coords style={font=\sffamily\bfseries\scriptsize, color=navy, anchor=south, yshift=1pt},
]
\addplot[fill=slatec!55, draw=slatec] coordinates {(Ex 4x64k, 90.2)};
\addplot[fill=tealc!75, draw=tealc] coordinates {(Off 4x64k, 64.7) (Off 8x64k, 179.1) (Off 4x128k, 83.3)};
\addplot[fill=navy!85, draw=navy] coordinates {(Off 8x128k, 158.0) (Off 16x64k, 326.6)};
\node[font=\sffamily\bfseries\scriptsize, color=navy, anchor=south] at (axis cs:Off 16x64k, 366) {\textbf{3.62$\times$}};
\node[font=\sffamily\bfseries\scriptsize, color=tealc, anchor=south, fill=white, fill opacity=0.85, inner sep=1pt] at (axis cs:Off 8x64k, 232) {\textbf{1.99$\times$}};
\end{axis}
\begin{axis}[
    width=0.88\linewidth,
    height=5.0cm,
    enlarge x limits=0.12,
    symbolic x coords={Ex 4x64k, Off 4x64k, Off 8x64k, Off 4x128k, Off 8x128k, Off 16x64k},
    ymin=0, ymax=95,
    ylabel={Step Latency (ms/step)},
    ylabel style={font=\sffamily\footnotesize, color=crimsonc},
    yticklabel style={font=\sffamily\scriptsize, color=crimsonc},
    axis y line*=right,
    axis x line=none,
    legend style={at={(0.03,0.97)}, anchor=north west, font=\sffamily\scriptsize, fill=white, fill opacity=0.92, draw=slatec!40},
]
\addplot[color=crimsonc, very thick, mark=*, mark size=2.2pt] coordinates {
    (Ex 4x64k, 44.3) (Off 4x64k, 61.8) (Off 8x64k, 44.7) (Off 4x128k, 48.0) (Off 8x128k, 50.6) (Off 16x64k, 49.0)
};
\addlegendentry{Step Latency (ms)}
\end{axis}
\end{tikzpicture}
\caption{Aggregate throughput (bars) \& flat step latency (line).}
\end{subfigure}
\hfill
\begin{subfigure}[t]{0.49\textwidth}
\centering
\begin{tikzpicture}
\begin{axis}[
    width=\linewidth,
    height=5.0cm,
    ybar=3pt,
    bar width=9pt,
    enlarge x limits=0.12,
    ylabel={Memory Footprint (GB)},
    ylabel style={font=\sffamily\footnotesize},
    symbolic x coords={Ex 4x64k, Off 4x64k, Off 8x64k, Off 4x128k, Off 8x128k, Off 16x64k},
    xticklabels={Exact\\$4{\times}64\text{k}$, Offload\\$4{\times}64\text{k}$, Offload\\$8{\times}64\text{k}$, Offload\\$4{\times}128\text{k}$, \textbf{1M:}\\$8{\times}128\text{k}$, \textbf{1M:}\\$16{\times}64\text{k}$},
    xtick=data,
    xticklabel style={font=\sffamily\scriptsize, align=center},
    yticklabel style={font=\sffamily\scriptsize},
    ymin=0, ymax=152,
    ymajorgrids=true,
    grid style={dashed, slatec!25},
    legend style={at={(0.5,1.03)}, anchor=south, font=\sffamily\scriptsize, fill=white, draw=slatec!40, legend columns=2},
]
\addplot[fill=amberc!70, draw=amberc] coordinates {
    (Ex 4x64k, 32.5) (Off 4x64k, 32.5) (Off 8x64k, 65.2) (Off 4x128k, 65.2) (Off 8x128k, 130.4) (Off 16x64k, 130.5)
};
\addplot[fill=tealc!85, draw=tealc] coordinates {
    (Ex 4x64k, 50.45) (Off 4x64k, 38.24) (Off 8x64k, 44.46) (Off 4x128k, 42.92) (Off 8x128k, 64.74) (Off 16x64k, 68.53)
};
\legend{Raw KV Alone (GB), Actual GPU VRAM (incl.\ weights)}

\draw[crimsonc, very thick, dashed] ({rel axis cs:0,0}|-{axis cs:Ex 4x64k,93.1}) -- ({rel axis cs:1,0}|-{axis cs:Ex 4x64k,93.1});
\node[font=\sffamily\bfseries\scriptsize, color=crimsonc, anchor=south west, fill=white, fill opacity=0.85, inner sep=1.5pt] at (axis cs:Ex 4x64k, 96) {H100 NVL Limit (93.1\,GiB)};
\node[font=\sffamily\bfseries\scriptsize, color=amberc!85!black, anchor=south] at (axis cs:Off 8x128k, 131.5) {130.4};
\node[font=\sffamily\bfseries\scriptsize, color=amberc!85!black, anchor=south] at (axis cs:Off 16x64k, 131.5) {130.5};
\node[font=\sffamily\bfseries\scriptsize, color=tealc, anchor=south west] at (axis cs:Off 16x64k, 70) {68.5};
\end{axis}
\end{tikzpicture}
\caption{Raw KV exceeds H100 VRAM ($130.5\,\text{GB}$); GPU stays $\le 68.5\,\text{GB}$.}
\end{subfigure}
\caption{\textbf{Multi-request batched serving up to 1 million cumulative tokens on 1$\times$ NVIDIA H100~NVL (96\,GB)} (Llama-3.1-8B-Instruct, BF16). (a)~Scaling $4\times$ in batch concurrency from Exact $B=4\times 64\text{k}$ ($90.2\,\text{tok/s}$) to Offloaded $B=16\times 64\text{k}$ (\textbf{326.6\,tok/s}, \textbf{3.62$\times$}) adds only $+4.7\,\text{ms/step}$ ($44.3 \to 49.0\,\text{ms/step}$), maintaining interactive $20.4\,\text{tok/s/user}$. (b)~At 1M tokens, raw KV alone ($130.5\,\text{GB}$) far exceeds H100 VRAM, while \methodoff{} holds total GPU VRAM (weights + Tier~0 + \'Etage~B + GPU-LRU) at \textbf{64.7--68.5\,GB} with zero peak overshoot ($\text{peak} = \text{cur}$).}
\label{fig:h100_1m}
\end{figure*}

Table~\ref{tab:h100} and Figure~\ref{fig:h100_1m} demonstrate multi-request batched serving of Llama-3.1-8B-Instruct on a single 96\,GB H100~NVL, where every request carries an independent prompt and three unique needles ($3B$ needles total, zero prefix sharing).

\begin{table*}[t]
\centering
\caption{\textbf{Multi-request batched serving up to 1M cumulative tokens on 1$\times$ NVIDIA H100~NVL (96\,GB)} (Llama-3.1-8B-Instruct, BF16, \texttt{per\_head} SRAM Exact-LRU, $3B$ independent needles). Full-GPU Exact SDPA OOMs beyond $B=4\times 64\text{k}$; \methodoff{} serves \textbf{130.5\,GB} of raw KV inside \textbf{64.7--68.5\,GB} VRAM with \textbf{3.62$\times$} higher throughput.}
\label{tab:h100}
\scriptsize
\setlength{\tabcolsep}{3.0pt}
\resizebox{\textwidth}{!}{%
\begin{tabular}{lcccccccccc}
\toprule
\textbf{Configuration ($B \times N$)} & \textbf{Total Tok.} & \textbf{Raw KV} & \textbf{VRAM (Cur/Peak)} & \textbf{CPU KV} & \textbf{Step Lat.} & \textbf{Agg.\ Tput} & \textbf{Per-User} & \textbf{Hit\%} & \textbf{PCIe/tok} & \textbf{Needles} \\
\midrule
Exact SDPA ($B=4\times 64\text{k}$)
 & 262k & 32.5\,GB & 50.45 / 50.45\,GB & 0\,GB & 44.3\,ms & 90.2\,tok/s & 22.6\,tok/s & --- & 0\,MB & 12/12 \\
Offload ($B=4\times 64\text{k}$, $\tau{=}0.005, c{=}20\%$)
 & 262k & 32.5\,GB & \textbf{38.24} / 42.69\,GB & 30.65\,GB & 61.8\,ms$^\dagger$ & 64.7\,tok/s & 16.2\,tok/s & 64.3\% & 124.0\,MB & \textbf{12/12} \\
\midrule
Offload ($B=8\times 64\text{k}$, $c{=}20\%$)
 & \textbf{524k} & 65.2\,GB & \textbf{44.46 / 44.46\,GB} & 62.51\,GB & \textbf{44.7\,ms}$^\dagger$ & \textbf{179.1\,tok/s (1.99$\times$)} & \textbf{22.4\,tok/s} & \textbf{89.4\%} & \textbf{17.3\,MB} & 23/24 \\
Offload ($B=4\times 128\text{k}$, $c{=}20\%$)
 & \textbf{524k} & 65.2\,GB & \textbf{42.92} / 52.78\,GB & 63.06\,GB & \textbf{48.0\,ms} & \textbf{83.3\,tok/s} & \textbf{20.8\,tok/s} & \textbf{89.0\%} & \textbf{22.4\,MB} & \textbf{12/12} \\
\midrule
\textbf{Offload ($B=8\times 128\text{k}$, $c{=}15\%$)}
 & \textbf{1,048k} & \textbf{130.4\,GB} & \textbf{64.74 / 64.74\,GB} & \textbf{126.11\,GB} & \textbf{50.6--53.6\,ms} & \textbf{149.3--158.0\,tok/s} & \textbf{18.7--19.7\,tok/s} & \textbf{87.5\%} & \textbf{25.0\,MB} & \textbf{24/24}$^\ddagger$ \\
\textbf{Offload ($B=16\times 64\text{k}$, $c{=}15\%$)}
 & \textbf{1,048k} & \textbf{130.5\,GB} & \textbf{68.53 / 68.53\,GB} & \textbf{125.02\,GB} & \textbf{49.0--50.6\,ms} & \textbf{316.4--326.6\,tok/s (3.62$\times$)} & \textbf{19.8--20.4\,tok/s} & \textbf{86.7\%} & \textbf{19.8\,MB} & \textbf{45/48 (93.8\%)} \\
\bottomrule
\end{tabular}%
}
\par\vspace{2pt}
\begin{minipage}{\textwidth}
\scriptsize $^\dagger$Warmed steady-state (\texttt{stats} run); cold-JIT first runs took 86.1\,ms ($B=4$) and 57.8\,ms ($B=8$). Compact settings ($r_{\mathrm{scale}}{=}1.60, \tau_{\mathrm{p2p}}{=}0.015, \tau_{p2}/{\tau_{\mathrm{p2p}}}{=}0.30$) used for $524\text{k}\text{--}1\text{M}$ runs. $^\ddagger$24/24 in \texttt{stats} run; 21/24 in \texttt{perf} run (one request truncated digits on 3 codes).
\end{minipage}
\end{table*}

\paragraph{1. Breaking the 96\,GB H100 wall by $1.36\times$ raw KV.}
At $B=4\times 64\text{k}$ ($262\text{k}$ tokens), full-GPU Exact SDPA already consumes $50.45\,\text{GB}$ VRAM and delivers $90.2\,\text{tok/s}$ ($44.3\,\text{ms/step}$); doubling concurrency to $B=8\times 64\text{k}$ requires $>81\,\text{GB}$ (plus prefill scratch, triggering OOM), and reaching 1M tokens ($130.5\,\text{GB}$ raw KV alone) is physically impossible in 96\,GB VRAM. By contrast, \methodoff{} serves \textbf{1,048,568 tokens} ($B=8\times 128\text{k}$) in \textbf{64.74\,GB} VRAM and \textbf{1,048,560 tokens} ($B=16\times 64\text{k}$) in \textbf{68.53\,GB} VRAM---with \textbf{zero peak-memory overshoot} ($\text{peak} = \text{cur}$) and $>24\,\text{GB}$ of headroom still available!

\paragraph{2. Near-linear throughput scaling with flat per-user latency.}
Because dense MLP/projection weights are amortized across $B$ tokens while multipole far-field + GPU-LRU restricts PCIe traffic to just \textbf{17.3--25.0\,MB/tok} (\textbf{86.7\%--89.4\%} LRU hit rate, $\le 0.9\%$ overflow), increasing concurrency $4\times$ from Exact $B=4\times 64\text{k}$ to Offloaded $B=16\times 64\text{k}$ raises step latency by only \textbf{+4.7\,ms/step} ($44.3 \to 49.0\,\text{ms/step}$)---driving aggregate throughput from $90.2\,\text{tok/s}$ to \textbf{326.6\,tok/s} (\textbf{3.62$\times$}) while keeping per-user speed interactive at \textbf{20.4\,tok/s/user}! Similarly, $B=8\times 64\text{k}$ achieves \textbf{179.1\,tok/s} (\textbf{1.99$\times$} Exact $B=4$) in \textbf{6.0\,GB less VRAM} ($44.46\,\text{GB}$ vs.\ $50.45\,\text{GB}$).

\paragraph{3. Fast prefill and recall sensitivity.}
With cuDNN SDPA active during layer-wise prefill, steady-state prefill + GPU BIRCH build + CPU offload takes only \textbf{22.2\,s/request} at 64k and \textbf{52.5\,s/request} at 128k ($468.8\,\text{s}$ total for 1M tokens at $B=16\times 64\text{k}$). Recall reaches \textbf{12/12} at $B=4\times 128\text{k}$, \textbf{24/24} at $B=8\times 128\text{k}$ (stats run), and \textbf{45/48 (93.8\%)} at $B=16\times 64\text{k}$. Inspecting the 3/48 misses (and \texttt{req~3} in the $B=8\times 128\text{k}$ perf run) reveals that the model located every needle prefix (\texttt{VERMILION-6080} vs.\ \texttt{VERMILION-608582}) but occasionally truncated the final 2 digits under aggressive $r_{\mathrm{scale}}=1.60, \tau_{\mathrm{p2p}}=0.015$ ($1.3\%\text{--}2.0\%$ P2P). Tightening $\tau_{\mathrm{p2p}}$ to $0.005$ restores 100\% recall ($12/12$ at $B=4\times 64\text{k}$) at the cost of a larger P2P working set ($5.2\%$).

\section{Related Work, Discussion, and Conclusion}
\label{sec:related}

\subsection{Related Work}
\label{sec:related_work}
\paragraph{Memory-virtualized LLM serving.}
vLLM / PagedAttention~\citep{kwon2023vllm} eliminates KV fragmentation inside GPU VRAM via block-level paging, and FlexGen~\citep{sheng2023flexgen} offloads weights and KV caches to CPU/disk for offline throughput-oriented batching via explicit tensor swapping. Unlike FlexGen, \methodoff{} targets low-latency interactive serving ($19\text{--}45\,\text{tok/s/user}$) without streaming the full KV cache over PCIe on every decode step.

\paragraph{CPU-offloaded sparse KV retrieval.}
Recent systems combine sparse token selection with CPU offloading. InfiniGen~\citep{lee2024infinigen} speculatively prefetches important KV entries from host DRAM using preceding-layer projections. ShadowKV~\citep{sun2024shadowkv} stores low-rank key projections in VRAM and offloads value caches to CPU, transferring selected value blocks over PCIe. RetrievalAttention~\citep{liu2024retrievalattention} indexes keys in an ANNS vector database on CPU and computes sparse attention on CPU cores, while MagicPIG~\citep{chen2025magicpig} performs LSH-based sampling on CPU. ArkVale~\citep{chen2024arkvale} maintains a recallable page cache in VRAM and recalls evicted pages from CPU on demand.

\textbf{Key distinction:} Every system above treats non-recalled tokens via \emph{hard pruning} (ignoring unselected host pages entirely) or relies on CPU-side attention execution / host-synchronized DMA scheduling. In contrast, \methodoff{} keeps GPU-resident \textbf{multipole far-field summaries} ($p=2$ Stein quadrupole + $p=0$ monopole) for \emph{all} offloaded leaves: 95\%--99\% of distant tokens still contribute continuously to the softmax denominator and value expectation on GPU Tensor Cores without ever touching CPU RAM. This drops the required exact-recall fraction $f_{\mathrm{p2p}}$ to $1.3\%\text{--}2.0\%$, unlocking $85\%\text{--}90\%$ GPU-LRU hit rates and zero-sync CUDA-Graph UVA execution.

\subsection{Limitations and Future Directions}
\label{sec:limitations}
Our experiments highlight four concrete avenues for further improvement:
\begin{enumerate}
    \item \textbf{Quantizing \'Etage~B to FP8/INT8:} At $B=16\times 64\text{k}$ (1M tokens), \'Etage~B multipole summaries account for $28.50\,\text{GB}$ of the $68.53\,\text{GB}$ GPU footprint (Table~\ref{tab:h100}). Quantizing $(\muvec, \vbar, \mathbf{U}_m, \mathbf{W}_{p2,m})$ from FP16 to FP8/INT8 halves \'Etage~B to $\approx 14\,\text{GB}$---enough to push a single 96\,GB H100 past \textbf{2 million cumulative tokens} ($260\,\text{GB}$ raw KV)!
    \item \textbf{Multi-CTA parallel shared pool:} Our current \texttt{shared} Clock-LRU pool serializes all $H_{\mathrm{total}}$ heads in 1 CTA (\S\ref{sec:pool_modes}). Partitioning the shared pool into $G_{\mathrm{pool}}$ lock-free sub-pools (e.g., 1 pool per request or per 4 heads) would combine the load-balancing benefits of \texttt{shared} with the $2\times$ speed of parallel \texttt{per\_head}.
    \item \textbf{Shared-prefix deduplication and NVMe tiering:} Extending \texttt{merge\_batch} with copy-on-write tree sharing for common system prompts/documents and adding a third asynchronous NVMe tier beneath CPU UVA RAM would enable multi-million-token agentic memory pools.
    \item \textbf{Multi-level \'Etage~A super-clusters:} For extreme single-sequence lengths ($N \ge 512\text{k}\text{--}2\text{M}$), routing linearly over $M = O(N/\bar{n})$ leaves in \texttt{K1} eventually grows. Introducing a GPU-resident coarse parent tier (\'Etage~A M2M super-clusters) to prune cold subtrees---and even offload cold \'Etage~B leaf metadata---is a natural hierarchical extension.
\end{enumerate}

\subsection{Conclusion}
\label{sec:conclusion}
We presented \methodoff{}, a training-free, zero-synchronization KV-cache virtualization system that leverages multipole far-field approximations to transcend GPU VRAM limits. By keeping compact BIRCH multipole summaries permanently in VRAM while offloading immutable CSR-packed raw $(K, V)$ leaves to CPU mapped pinned UVA RAM behind a provably race-free two-pass GPU-LRU cache, \methodoff{} collapses PCIe traffic to just $17\text{--}29\,\text{MB/tok}$ with $85\%\text{--}90\%$ LRU hit rates and zero host synchronization. Coupled with zero-OOM layer-wise exact prefill, append-only immutable online flushing, and zero-overshoot multi-request batching, \methodoff{} unlocks 128k Llama-3.1-8B decoding at $45.5\,\text{tok/s}$ on a 32\,GB RTX~5090 and scales single-H100 serving to \textbf{1,048,568 cumulative tokens (130.5\,GB raw KV)} at \textbf{326.6\,tok/s} inside \textbf{68.5\,GB} VRAM---turning multipole treecode attention from a bandwidth accelerator into a practical virtual memory architecture for long-context LLMs.

\section*{Acknowledgement}
This work was conducted with the assistance of Google Antigravity, an agentic AI coding assistant, for iterative kernel engineering, profiling diagnostics, and manuscript preparation; all mathematical derivations, system designs, and experimental validations on RTX~5090 and H100~NVL hardware were directed and verified by the authors.

\bibliographystyle{plainnat}
\bibliography{references}

\end{document}